\documentclass[aps,prc,reprint,amsmath,amssymb,superscriptaddress,nofootinbib,floatfix]{revtex4-2}
\usepackage{graphicx,bm,slashed}

\begin{document}

\title{Proton Pauli current in a Regge description of kaon electroproduction\\with tensor-meson exchange}

\author{Byung-Geel Yu}
\email{bgyu@kau.ac.kr}
\affiliation{Center for Exotic Nuclear Studies, Institute for Basic Science, Daejeon 34126, Korea}
\affiliation{Research Institute of Basic Science, Korea Aerospace University, Goyang 10540, Korea}

\author{Tae Keun Choi}
\affiliation{Department of Physics, Yonsei University, Wonju 26493, Korea}
\author{Kook-Jin Kong}

\affiliation{Research Institute of Basic Science, Korea Aerospace
University, Goyang 10540, Korea}

\date{\today}

\begin{abstract}
We study forward $K^+\Lambda$ and $K^+\Sigma^0$ electroproduction
in a Regge model based on $K$ and $K^*(892)$ exchange, extended to
include $K_1(1270)$ and $K_2^*(1430)$ exchange. Gauge invariance
of charged-kaon exchange requires the $s$-channel proton pole,
which contains both the Dirac and Pauli form factors for the
coupling of the photon to the proton charge and anomalous
magnetic moment. The proton form factors are described either by dipole
forms or by moments of generalized parton distributions (GPDs),
and the dipole and GPD descriptions give similar results. Since
$F_2^p/F_1^p$ decreases rapidly with increasing $Q^2$, the effect
of the Pauli current on the transverse response falls off quickly,
whereas the longitudinal response remains sensitive to the Pauli
current.
At forward angles the Pauli and kaon-exchange contributions to the
longitudinal amplitude have the same spin structure and share a
Regge phase. The Pauli current therefore changes the effective
kaon form factor inferred from the longitudinal cross section by
about 20\% at the lowest measured $Q^2$, with smaller shifts at
higher $Q^2$, and must be taken into account in the analysis of
separated cross sections. Tensor-meson $K_2^*$ exchange
prevents the $K$ and $K^*$ contributions from becoming excessive and
provides a $t$-channel background consistent with $SU(3)_F$
symmetry. In the present model the predicted normal polarization
of the recoiling $\Lambda$ is dominated by tensor exchange and
depends only weakly on the proton form factors.
\end{abstract}
\maketitle

\section{Introduction}

Kaon electroproduction offers a means of studying the charge form
factor of the kaon beyond the range of momentum transfers
accessible in elastic kaon--electron scattering. In the reactions
$p(e,e'K^+)\Lambda$ and $p(e,e'K^+)\Sigma^0$ the same kaon
electromagnetic vertex enters both channels, whereas the relative
strengths of the meson exchanges differ. An important question is
whether a comparison of the two channels can distinguish the
contribution of the kaon pole from that of the proton current.

At forward angles the proximity of the kaon pole favors its
contribution to the longitudinal cross section. In parallel
kinematics the direct kaon pole has no transverse matrix element.
The transverse cross section then provides an independent test
of the proton current and the other meson exchanges. At finite
$Q^2$ the proton current also contributes to the longitudinal
amplitude. How well this contribution is known bears directly
on the determination of $F_K$ from a longitudinal-transverse
separation.

In the Regge description of Guidal, Laget, and Vanderhaeghen
(GLV)~\cite{GLV1997,Guidal2000}, $K$ and $K^*(892)$ exchange
account for the forward production of $K^+\Lambda$ and
$K^+\Sigma^0$. The charged-kaon pole by itself does not conserve
the electromagnetic current. Current conservation is restored by
including the electric part of the $s$-channel proton pole and
assigning it the same Regge factor as the kaon exchange. The
photon, however, couples to the physical proton through both its
charge and its anomalous magnetic moment, so that the proton pole
also contains a magnetic (Pauli) term. This term is conserved by
itself. Regge models of forward kaon production, including our
earlier photoproduction study~\cite{bgyu2011}, have considered
only the charge coupling. The exclusion of the magnetic coupling
is a limitation of these models.

There is a phenomenological reason for omitting this term in
photoproduction. In a Regge-plus-resonance analysis of
$\gamma p\to K^+\Lambda$, Byd\v{z}ovsk\'y and Skoupil
\cite{Bydzovsky2019} found that the magnetic coupling suppressed
the forward cross section. They omitted it on grounds of duality.
To examine the origin of the suppression, we separate the
interference of the Pauli term with the Dirac term from its
interference with the meson exchanges. At zero angle near
$W=1.84$ GeV the dominant destructive interference occurs
between the Dirac and Pauli terms of the proton current. Once the strong
and radiative couplings are fixed, the normalization of the
electromagnetic vertices at $Q^2=0$ leaves no freedom to change
this interference by varying the electromagnetic cutoffs.

The situation changes for a virtual photon. In the Regge model of
Vrancx, Ryckebusch, and Nys (VRN)~\cite{VRN2014}, the Dirac form
factor of the intermediate proton has an energy-dependent cutoff.
Here we retain the Pauli coupling as well and ask whether the
rapid decrease of its form factor allows the full proton current
to be used in electroproduction. We follow the interference from
the photon point to finite $Q^2$, where both $F_2^p/F_1^p$ and the
kinematics of the proton pole determine the relative strength of
the Dirac and Pauli terms. Although the Pauli current is
orthogonal to the photon four-momentum, it has a nonvanishing
projection on the longitudinal polarization vector. Its effect on
the transverse cross section can therefore become small while its
contribution to the longitudinal amplitude is still appreciable.

A related question concerns the strength assigned to $K^*(892)$
exchange. In the two-trajectory model of GLV the $K^*$ carries
the entire natural-parity exchange amplitude. The resulting
$K^*pY$ couplings are considerably larger in magnitude than the
values inferred from $SU(3)_F$ symmetry. In our earlier study
of kaon photoproduction~\cite{bgyu2011}, the inclusion of
$K_2^*(1430)$ exchange allowed us to use the $SU(3)_F$ values
and improved the description of the $\Lambda$ recoil polarization.
For virtual photons we use the $K^*pY$ and $K_2^*pY$
couplings of that calculation and include $K_1(1270)$ exchange.
To use the angular dependence to constrain the proton and
kaon vertices, one must also account for these exchanges.
We therefore examine their contributions to the unseparated
cross section and to the interference between photon helicity
amplitudes.

The measured $Q^2$ dependence of exclusive meson production
also raises the question of how to relate the electromagnetic
vertices in a hadronic amplitude to the quark structure of the
participating hadrons. Many of the kaon measurements were made
in the resonance region. Even in the forward measurements at
$W\simeq 2$ GeV the range in $Q^2$ is limited. The first moments of generalized
parton distributions (GPDs) relate the form factors to the
momentum distributions of the valence quarks~\cite{Guidal2005,Diehl2013}.
For the proton, the first moments of $H_v^q$ and $E_v^q$
give the Dirac and Pauli form factors, respectively. We use
the same moment representation to parametrize the vertices
in the production amplitude, allowing the slopes to differ
from those inferred from elastic scattering.
The reaction mechanism is described by hadron exchange, without
assuming hard-scattering factorization of the production amplitude
\cite{CFS1997}.

We compare three choices for the proton and kaon vertices.
Models~I and II include both the Dirac and Pauli terms. Model~I
uses dipole forms for $F_1^p$ and $F_2^p$ and a monopole for
$F_K$. Model~II uses GPD moments for all three form factors.
Model~I$^\ast$ contains only the Dirac term, with a dipole $F_1^p$
and a monopole $F_K$, for comparison with the conventional
approach. To isolate the Pauli contribution we also evaluate
Model~II without it, with all other parameters fixed.

In comparing these descriptions, we ask how much of the
difference between their predictions can be traced to the
kaon vertex alone. We first replace the kaon form factor while
holding the proton form factors fixed and then change both
vertices. At zero angle only the second step can affect the
transverse cross section. In the longitudinal amplitude the
changes at the proton and kaon vertices can partially cancel. A comparison
of the unseparated cross sections alone would give little
indication of such a cancellation.

The separated cross sections measured in Halls C and A at Jefferson
Laboratory~\cite{Mohring2003,Coman2010,Carmignotto2018,CarmignottoThesis}
allow us to examine the $Q^2$ and $W$ dependences of the
longitudinal and transverse responses. The extraction of $F_K$ in parallel kinematics is
also of interest for the Hall C KaonLT experiment~\cite{KaonLT}.
At zero angle the kaon and Pauli terms in the longitudinal
amplitude have the same spin dependence. Since both belong to the
Reggeized pole terms, they also share a Regge phase. At a single $W$ and $Q^2$ a
change in $F_K$ can then compensate for exclusion of the
Pauli term. The experimental $L/T$
separation follows from the dependence of the cross section on
the virtual-photon polarization. The treatment of the proton current
enters when one infers $F_K$ from the longitudinal cross section.
Away from zero angle the kaon and Pauli
contributions have different spin structures. Measurements
over a range of $t$ at fixed $Q^2$, together with the transverse
cross section, can therefore help separate the kaon contribution
from the Pauli contribution.
A related issue arises in the extraction of
the pion form factor~\cite{Perry2019}.

Finally, the azimuthal distributions measured by CLAS
\cite{Ambrozewicz2007,Carman2013} give access to the relative
phases of the production amplitudes. In particular, the
transverse-transverse response measures the interference of
amplitudes for opposite photon helicities. We examine whether the
same tensor exchange that supplies strength to the unseparated
cross section also accounts for this interference in the two
channels.

Section~II presents the Regge amplitudes and the meson--baryon
couplings. In Sec.~III we specify the electromagnetic form
factors. Section~IV compares the calculations with the separated
cross sections and the CLAS interference data. Our conclusions
are given in Sec.~V.

\section{Reaction amplitude}

\subsection{Kinematics and response functions}

For $\gamma^*(k)+p(p)\to K^+(q)+Y(p')$, we use $Q^2=-k^2$,
$s=W^2=(p+k)^2$, and $t=(q-k)^2$. The polar angle $\theta_K$ is
measured with respect to the virtual photon in the hadronic
center-of-mass frame. We write the virtual-photon cross section in
the convention of Ref.~\cite{Carman2013} as
\begin{align}
\frac{d\sigma_v}{d\Omega}
 &= \frac{d\sigma_U}{d\Omega}
 +\epsilon\frac{d\sigma_{TT}}{d\Omega}\cos 2\phi \nonumber\\
 &\quad+\sqrt{\epsilon(1+\epsilon)}\,
 \frac{d\sigma_{LT}}{d\Omega}\cos\phi \nonumber\\
 &\quad+h\sqrt{\epsilon(1-\epsilon)}\,
 \frac{d\sigma_{LT'}}{d\Omega}\sin\phi ,
 \label{eq:response}\\
\frac{d\sigma_U}{d\Omega}
 &=\frac{d\sigma_T}{d\Omega}
 +\epsilon\frac{d\sigma_L}{d\Omega}.
 \label{eq:unseparated}
\end{align}
Here $\Omega$ is the kaon solid angle in the hadronic
center-of-mass frame, $\phi$ is the angle
between the lepton and hadron planes, $\epsilon$ is the virtual-photon
polarization, and $h=\pm1$ denotes the electron helicity. For a partially
polarized beam the last term is multiplied by the magnitude of the beam
polarization. To convert responses defined with
$\sqrt{2\epsilon(1\pm\epsilon)}$ to Eq.~(\ref{eq:response}), we
multiply the $LT$ and $LT'$ interference terms by $\sqrt{2}$.
For the azimuthally integrated longitudinal and transverse cross sections we use
\begin{equation}
\frac{d\sigma_i}{dt}=\frac{\pi}{|\bm k^*|\,|\bm q^*|}\,\frac{d\sigma_i}{d\Omega},
\qquad i=L,T ,
\end{equation}
where $\bm k^*$ and $\bm q^*$ are the photon and kaon momenta in the center-of-mass frame.

\subsection{Charged-kaon and proton currents}

For a pseudoscalar $KpY$ coupling the sum of the charged-kaon and
proton pole terms can be written, up to an overall phase, as
\begingroup
\medmuskip=3mu
\begin{align}
 {\cal M}_{Kp}={}&ie g_{KpY}\bar u_Y(p')\gamma_5
 \left[\frac{\slashed{p}+\slashed{k}+M}{s-M^2}\Gamma_p
       +\frac{\Gamma_K}{t-m_K^2}\right]u_p(p)
  \nonumber\\
 &\times (t-m_K^2)\mathcal R_K(s,t),
 \label{eq:charged}
\end{align}
\endgroup
where $M$ is the proton mass. To allow for different form factors
at the two vertices we use the prescription of Gross and Riska
\cite{GrossRiska1987}. With $\sigma^{\mu\nu}=
i[\gamma^\mu,\gamma^\nu]/2$, the vertices in units of $e$ are
\begin{align}
\Gamma_p={}&\slashed{\epsilon}+(F_1^p-1)
 \left(\slashed{\epsilon}-\frac{\epsilon\cdot k\,\slashed{k}}{k^2}\right)
 +\frac{i\kappa_p F_2^p}{2M}\sigma^{\mu\nu}\epsilon_\mu k_\nu ,
 \label{eq:proton}\\
\Gamma_K={}&\epsilon\cdot(2q-k)+(F_K-1)
 \left(\epsilon-\frac{\epsilon\cdot k\, k}{k^2}\right)\cdot(2q-k).
 \label{eq:kaon}
\end{align}
Charge normalization gives $F_1^p(0)=1$ and $F_K(0)=1$.
We factor out the proton anomalous magnetic moment
$\kappa_p=1.793$, so that the reduced Pauli form factor
satisfies $F_2^p(0)=1$.
For $Q^2>0$, $\Gamma_p(\epsilon\to k)=\slashed{k}$ and
$\Gamma_K(\epsilon\to k)=m_K^2-t$. The Dirac equation for the
incident proton then gives gauge invariance,
\begin{equation}
 {\cal M}_{Kp}(\epsilon\to k)\ \propto\
 \bar u_Y\gamma_5(Q_p-Q_{K^+})u_p=0 .
\end{equation}
Here $Q_p$ and $Q_{K^+}$ are the charges in units of $e$.
The form-factor-dependent parts of both vertices vanish
separately under $\epsilon\to k$. For a real photon we
take the limit of the transverse amplitudes.

The proton charge term restores current conservation for
Reggeized kaon exchange. The Pauli current is conserved,
since $k_\mu\sigma^{\mu\nu}k_\nu=0$. The photon couples to the
proton through its charge and magnetic moment at a single
vertex. The Dirac and Pauli couplings are therefore parts of
one proton pole term, and the entire pole is multiplied by
the kaon Regge factor $(t-m_K^2){\cal R}_K$. Its
conservation does not make the Pauli current an
independent term. The common factor preserves the relative
strength and phase of the charge and magnetic couplings fixed by the proton
charge and anomalous magnetic moment, introduces no
additional parameter, and approaches unity at the kaon pole.
Section~\ref{sec:longitudinal} shows what is lost when the
vertex is split.

For a longitudinal photon with
$\epsilon_L^\mu=(|\bm k^*|,0,0,k^{*0})/Q$, the antisymmetric
combination $\epsilon_L^0 k^{*3}-\epsilon_L^3 k^{*0}$ equals $Q$.
The Pauli vertex thus contributes to $d\sigma_L/d\Omega$ at finite $Q^2$.
The consequences for the separated responses at zero angle
are discussed in Sec.~\ref{sec:pauli}.

\subsection{Regge exchanges and couplings}\label{sec:regge}

We add the gauge-invariant $K^*(892)$, $K_1(1270)$, and
$K_2^*(1430)$ currents to Eq.~(\ref{eq:charged}).
Table~\ref{tab:couplings} compares the nonstrange couplings
of NSC97a~\cite{NSC97a}, GLV~\cite{GLV1997}, and Kaskulov
and Mosel (KM)~\cite{KM2010} with those of our pion
photoproduction model~\cite{YuChoiKim2011PRC}.
We use the vector and tensor vertices of Ref.~\cite{bgyu2011} and
the axial-vector structures of
Refs.~\cite{YuChoiKim2011PRC,ChoiKongYu2015}.
We represent the two axial couplings by effective residues
on the same $K_1(1270)$ trajectory, leaving the mixing of the
two strange axial states unresolved.
We use the metric $g^{\mu\nu}={\rm diag}(1,-1,-1,-1)$ and
$\epsilon^{0123}=+1$, so that $\epsilon_{0123}=-1$ in both the
vector and tensor exchange amplitudes. The $K^*$ and $K_2^*$
amplitudes each contain one Levi-Civita tensor and carry no
explicit factor $i$. With this convention they are the
amplitudes of Ref.~\cite{bgyu2011} multiplied by the monopole
transition form factors of Eq.~(\ref{eq:mono}), with
$F_{K^*}(0)=F_{K_2^*}(0)=1$. The kaon and proton terms in
Eq.~(\ref{eq:charged}) carry the factor $i$, and the axial-vector
amplitudes carry the explicit factor $-i$ of
Refs.~\cite{YuChoiKim2011PRC,ChoiKongYu2015}. These conventions
fix the relative signs of the amplitudes before the Regge factors
are introduced. For spin $J$ we use the
propagator
\begin{equation}
\mathcal R_J=
\frac{\pi\alpha'_J\,\xi_J(t)}
{\sin[\pi\alpha_J(t)]\Gamma[1+\alpha_J(t)-J]}
\left(\frac{s}{s_0}\right)^{\alpha_J(t)-J},
\end{equation}
where $s_0=1$ GeV$^2$. The $K$ and $K_2^*$ trajectories carry the
rotating phase $\xi_J=e^{-i\pi\alpha_J(t)}$, whereas the $K^*$ and
$K_1$ trajectories carry the constant phase $\xi_J=1$. The relative
sign of the residues of exchange-degenerate partners is not fixed
by the Regge theory itself, and both choices of phase are used in
Regge analyses of kaon photoproduction~\cite{Corthals2006}.
With these phases our photoproduction calculation~\cite{bgyu2011}
improves its description of the $\Lambda$ recoil polarization and
changes $d\sigma/dt$ by at most about 10\%.
At zero angle the $K^*$ amplitude is purely transverse. Its phase
therefore changes the forward transverse response through
interference while leaving the longitudinal response unchanged.
With all couplings and cutoffs fixed, replacing $\xi_{K^*}=1$ by
$e^{-i\pi\alpha_{K^*}(t)}$ leaves $d\sigma_L/d\Omega$ for
$K^+\Lambda$ at $W=1.84$ GeV unchanged, but lowers
$d\sigma_T/d\Omega$ at $Q^2=2$ GeV$^2$ from 127 to 59 nb/sr,
compared with the measured $164\pm21$ nb/sr~\cite{Mohring2003}. With $t$ and squared masses in GeV$^2$,
the trajectories are
\begin{align}
\alpha_K&=0.70(t-m_K^2),\label{eq:traj-K}\\
\alpha_{K_1}&=1+0.70(t-m_{K_1}^2),\label{eq:traj-K1}\\
\alpha_{K^*}&=0.25+0.83t,\label{eq:traj-Kstar}\\
\alpha_{K_2^*}&=2+0.83(t-m_{K_2^*}^2).\label{eq:traj-K2star}
\end{align}

\begin{table}[!tbp]
\caption{Nonstrange meson--nucleon couplings and the corresponding
$SU(3)_F$ parameters $\alpha_F$ (upper panel). The lower panel
lists the strange-meson couplings common to all three models.
A dash indicates that no value is quoted.}
\label{tab:couplings}
\begingroup
\setlength{\tabcolsep}{1.65pt}
\begin{ruledtabular}
\begin{tabular}{lccccc}
Coupling & NSC97a~\cite{NSC97a} & GLV & KM~\cite{KM2010} & Ref.~\cite{YuChoiKim2011PRC} & $\alpha_F$\\
\hline
$g_{\pi NN}$       & 13.15 & 13.4 & 13.4 & 13.4 & 0.25\\
$g^v_{\rho NN}$    & 2.97 & 3.4 & 3.4 & 2.6 & 1.00\\
$g^t_{\rho NN}$    & 12.52 & 20.74 & 20.74 & 16.12 & 0.40\\
$g^v_{a_1 NN}$     & -- & -- & $7.1\pm1.0$ & 6.7 & 0.365\\
$g^t_{b_1 NN}$     & -- & -- & -- & $-14$ & 0.45\\
$g^{(1)}_{a_2 NN}$ & -- & -- & -- & 1.40 & 2.25\\
$g^{(2)}_{a_2 NN}$ & -- & -- & -- & 0 & 0.21\\
\hline\hline
\multicolumn{2}{l}{Coupling} & \multicolumn{2}{c}{$p\to\Lambda$} &
\multicolumn{2}{c}{$p\to\Sigma^0$}\\
\hline
\multicolumn{2}{l}{$g_{KpY}$} & \multicolumn{2}{c}{$-11.54$} & \multicolumn{2}{c}{$6.70$}\\
\multicolumn{2}{l}{$g^v_{K^*pY}$} & \multicolumn{2}{c}{$-4.50$} & \multicolumn{2}{c}{$-2.60$}\\
\multicolumn{2}{l}{$g^t_{K^*pY}$} & \multicolumn{2}{c}{$-16.70$} & \multicolumn{2}{c}{$3.20$}\\
\multicolumn{2}{l}{$g^v_{K_1pY}$} & \multicolumn{2}{c}{$-6.70$} & \multicolumn{2}{c}{$1.81$}\\
\multicolumn{2}{l}{$g^t_{K_1pY}$} & \multicolumn{2}{c}{$15.36$} & \multicolumn{2}{c}{$-1.40$}\\
\multicolumn{2}{l}{$g^{(1)}_{K_2^*pY}$} & \multicolumn{2}{c}{$-4.45$} & \multicolumn{2}{c}{$-4.90$}\\
\multicolumn{2}{l}{$g^{(2)}_{K_2^*pY}$} & \multicolumn{2}{c}{$0$} & \multicolumn{2}{c}{$0$}\\
\end{tabular}
\end{ruledtabular}
\endgroup
\end{table}

The radiative couplings $g_{\gamma KK^*}$, $g_{\gamma KK_1}$,
and $g_{\gamma KK_2^*}$ are 0.254, 0.071, and 0.276, respectively,
with a mass scale of 1 GeV in the electromagnetic vertices.
The vector and tensor couplings of the $K^*pY$ vertex in
Table~\ref{tab:couplings} are those of our photoproduction
calculation \cite{bgyu2011}. The difference from GLV is
particularly pronounced for the vector coupling. For
$\Lambda$ and $\Sigma^0$, respectively, GLV used $-23$ and
$-25$ in both photo- and electroproduction
\cite{GLV1997,Guidal2000}. The $SU(3)_F$ values $-4.5$ and
$-2.6$ are close to those of the Nijmegen soft-core potential NSC97a
\cite{NSC97a}.

For the pseudoscalar coupling, the photoproduction value
$g_{Kp\Sigma^0}=4.47$ of Ref.~\cite{bgyu2011} underestimates
the forward transverse cross section for $K^+\Sigma^0$
electroproduction at all four settings of Ref.~\cite{Mohring2003}.
We therefore adopt $\alpha_F=0.25$ in the pseudoscalar sector,
which gives $g_{Kp\Sigma^0}=(1-2\alpha_F)g_{\pi NN}=6.70$.
At $W=1.84$ GeV and $Q^2=0.52$ GeV$^2$, this change alone
raises $d\sigma_T/d\Omega$ in Model~II from 24 to
54 nb/sr, compared with the measured $57\pm17$ nb/sr.
The $F/(F+D)$ ratios for different meson multiplets are
independent.

For the tensor meson we use the flavor relations~\cite{bgyu2011}
\begin{align}
g^{(1)}_{K_2^*p\Lambda}&=-(1+2\alpha_F)g^{(1)}_{a_2NN}/\sqrt{3},
\label{eq:tensor-Lambda}\\
g^{(1)}_{K_2^*p\Sigma^0}&=(1-2\alpha_F)g^{(1)}_{a_2NN},\label{eq:tensor-Sigma}
\end{align}
with $g^{(1)}_{a_2NN}=1.40$ and $\alpha_F=2.25$. The strength of
tensor exchange for virtual photons depends additionally on the
transition form factor. Guided by the unseparated CLAS cross sections
at intermediate kaon angles (Sec.~\ref{sec:interf}), we adopt
a common cutoff $\Lambda_{K_2^*}=1.35$ GeV for all three models.
For the $\gamma^*KK^*$ transition we use $\Lambda_{K^*}=2.0$ GeV
in all models.

\section{Electromagnetic form factors}

\subsection{Conventional parametrization}

With $\tau=Q^2/(4M^2)$ and $\mu_p=1+\kappa_p$, we write the Dirac
and reduced Pauli form factors as
\begin{align}
 F_1^p(Q^2)&=\frac{1+\mu_p\tau}{1+\tau}
       \left(1+\frac{Q^2}{\Lambda_1^2}\right)^{-2},\label{eq:dip-Dirac}\\
 F_2^p(Q^2)&=\frac{1}{1+\tau}
       \left(1+\frac{Q^2}{\Lambda_2^2}\right)^{-2}.
 \label{eq:dip}
\end{align}
For the kaon and the three meson transitions we use monopoles
\begin{equation}\label{eq:mono}
 F_{\varphi}(Q^2)=\left(1+\frac{Q^2}{\Lambda_{\varphi}^2}\right)^{-1},
 \quad \varphi=K,K^*,K_1,K_2^* .
\end{equation}
Model~I includes both the Dirac and Pauli terms, whereas
Model~I$^\ast$ contains only the Dirac term. Compared with
Model~I$^\ast$, Model~I has a softer Dirac form factor and
harder form factors for $K$ and $K_1$
(Table~\ref{tab:ff}). Their comparison alone therefore cannot
isolate the effect of the Pauli term.

\begin{table}[!tbp]
\caption{Electromagnetic input. Cutoffs are in GeV. The slopes
$(\alpha'_1,\alpha'_2,\alpha'_q)$ in Model~II are
$(0.25,1.50,0.50)$ in GeV$^{-2}$.}
\label{tab:ff}
\begin{ruledtabular}
\begin{tabular}{lccc}
Vertex & I & I$^\ast$ & II\\ \hline
$F_1^p$ & 1.45 & 1.55 & GPD\\
$F_2^p$ & 0.775 & omitted & GPD\\
$F_K$ & 1.30 & 1.20 & GPD (A)\\
$K^*$ & 2.00 & 2.00 & 2.00\\
$K_1$ & 1.30 & 1.20 & 1.30\\
$K_2^*$ & 1.35 & 1.35 & 1.35\\
\end{tabular}
\end{ruledtabular}
\end{table}

\subsection{Proton form factors from GPD moments}

At zero skewness the first moments of the valence GPDs $H_v^q$ and
of the nucleon helicity-flip distribution $E_v^q$ give the proton
Dirac and Pauli form factors, respectively~\cite{Guidal2005,Diehl2013},
\begin{align}
 F_1^p(Q^2)&=\sum_{q=u,d}e_q\int_0^1 dx\,H_v^q(x,0,-Q^2),
 \label{eq:gpd1}\\
 \kappa_p F_2^p(Q^2)&=\sum_{q=u,d}e_q\int_0^1 dx\,E_v^q(x,0,-Q^2),
 \label{eq:gpd2}
\end{align}
where $e_u=2/3$ and $e_d=-1/3$. In Model~II we use the
modified Regge profile of Ref.~\cite{Guidal2005} with
independent slopes for $H_v^q$ and $E_v^q$,
\begin{align}
 H_v^q(x,0,-Q^2)&=\frac{n_q}{N_q^H}\,q_v(x)
                  x^{\alpha'_1(1-x)Q^2},\label{eq:valence-H}\\
 E_v^q(x,0,-Q^2)&=\frac{\kappa_q}{N_q^E}\,(1-x)^{\eta_q}q_v(x)
                  x^{\alpha'_2(1-x)Q^2}.
 \label{eq:valenceGPD}
\end{align}
Here $(n_u,n_d)=(2,1)$, $(\kappa_u,\kappa_d)=(1.673,-2.033)$,
and $(\eta_u,\eta_d)=(1.713,0.566)$. We normalize each flavor
with $N_q^H=\int_0^1 dx\,q_v(x)$ and
$N_q^E=\int_0^1 dx\,(1-x)^{\eta_q}q_v(x)$.
The valence distributions~\cite{Martin2002,Guidal2005} are
\begin{align}
 &u_v(x)=0.262\,x^{-0.69}(1-x)^{3.50}
 (1+3.83\sqrt{x}+37.65x),\label{eq:valence-u}\\
 &d_v(x)=0.061\,x^{-0.65}(1-x)^{4.03}
 (1+49.05\sqrt{x}+8.65x).
 \label{eq:valencePDF}
\end{align}
At $Q^2=0$ the flavor integrals give $n_q$ and $\kappa_q$,
so that the moments reproduce the proton charge and anomalous
magnetic moment.

\begin{figure}[!tbp]
\centering
\includegraphics[width=\columnwidth]{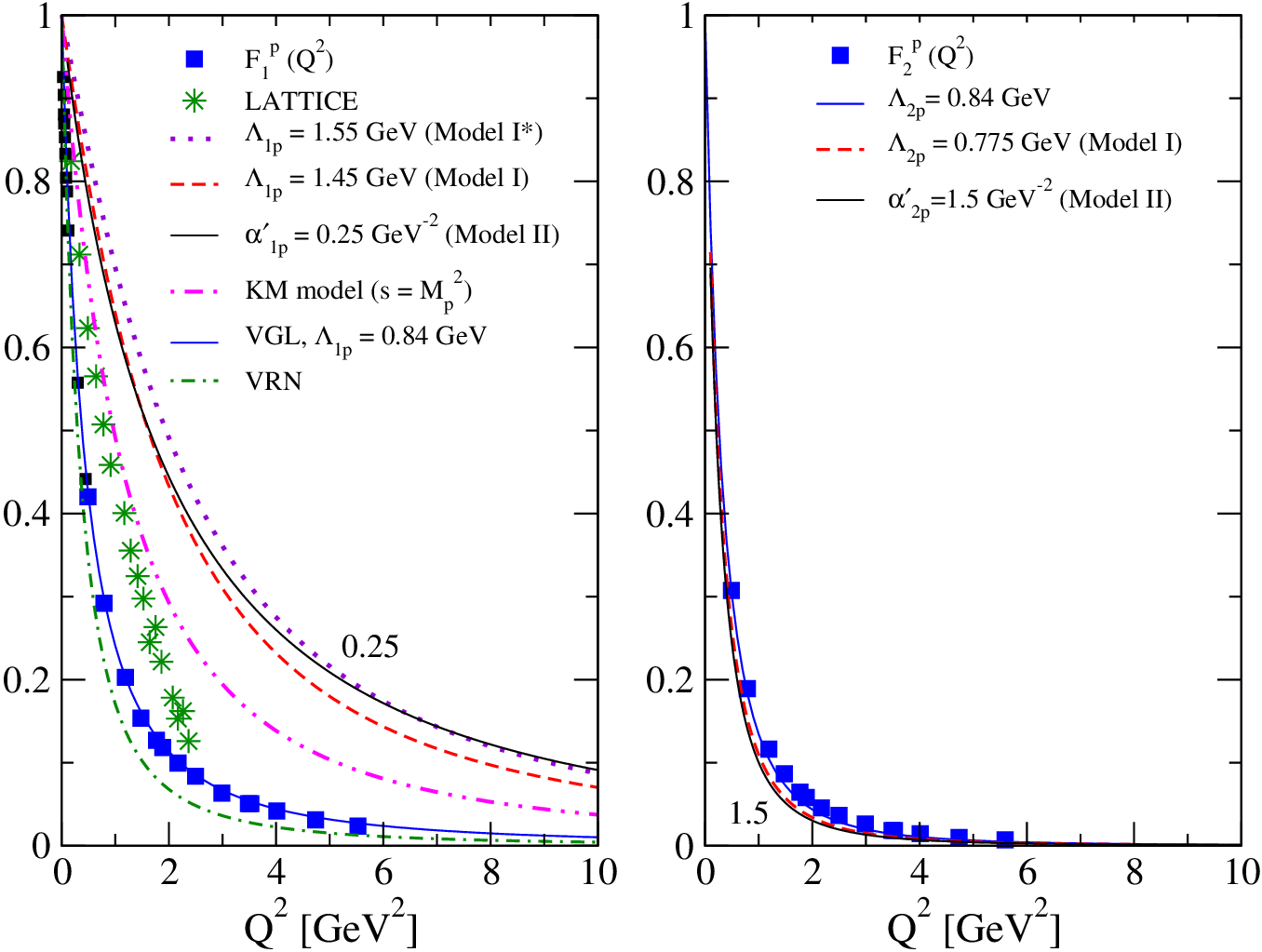}
\caption{Dirac and reduced Pauli form factors of the proton. The
solid black curves are the GPD moments in Model~II. On the
left, the dashed and dotted curves show $F_1^p$ in Models~I
and I$^\ast$, respectively. On the right, the dashed curve
shows $F_2^p$ in Model~I with $\Lambda_2=0.775$ GeV. Elastic scattering
\cite{Sill1993,Gayou2002,Punjabi2005,Perdrisat2007} and lattice
results \cite{Alexandrou2006} are shown for comparison, together
with reference parametrizations from
Refs.~\cite{Guidal2000,KM2010,VRN2014}.}
\label{fig:proton}
\end{figure}

Figure~\ref{fig:proton} illustrates the difference between
the effective proton vertex in electroproduction and the
elastic vertex. The small slope $\alpha'_1$ gives a hard
Dirac form factor. In $E_v^q$ the factor $(1-x)^{\eta_q}$
reduces the weight of large $x$, where the Regge profile
depends weakly on $Q^2$. The slopes and the factor $(1-x)^{\eta_q}$
can be examined separately. At $Q^2=0.52$ GeV$^2$, Model~II gives
$F_2^p/F_1^p=0.30$. Setting both $\eta_q$ to zero and
renormalizing the moments raises this ratio to 0.37.
With the original $\eta_q$ and the common slope
$\alpha'_1=\alpha'_2=1.105$ GeV$^{-2}$ of
Ref.~\cite{Guidal2005} gives 0.78. Thus the choice of
slopes plays the larger role at this momentum transfer.
The values in Table~\ref{tab:ff} characterize the production
vertex with an intermediate proton of virtuality $s-M^2$.
The profile parameters of Model~II therefore describe an
effective production vertex and are not a determination of
the on-shell nucleon GPDs.

\subsection{Charged-kaon form factor}

For a $K^+$ we use positive momentum fractions for the valence $u$
and $\bar s$ constituents. The antiquark then carries charge
$+1/3$. In terms of zero-skewness distributions,
\begin{align}
 &F_K(Q^2)=\int_0^1 dx\left[\frac{2}{3}H_K^u(x,0,-Q^2)
 +\frac{1}{3}H_K^{\bar
s}(x,0,-Q^2)\right],
 \label{eq:gpdK}\\
 &H_K^f(x,0,-Q^2)=N_f x^{-a}(1-x)^{b_f}
 x^{\alpha'_q(1-x)Q^2},
 \label{eq:Hkaon}
\end{align}
where $b_u=b-\Delta$ and $b_{\bar s}=b+\Delta$.
The slope $\alpha'_q$ is the same for both valence flavors.
The momentum transfer at the electromagnetic
vertex is $-Q^2$, distinct from the Mandelstam variable $t$ of the
production reaction. The normalization is given in the Appendix.

\begin{figure}[!tbp]
\centering
\includegraphics[width=\columnwidth]{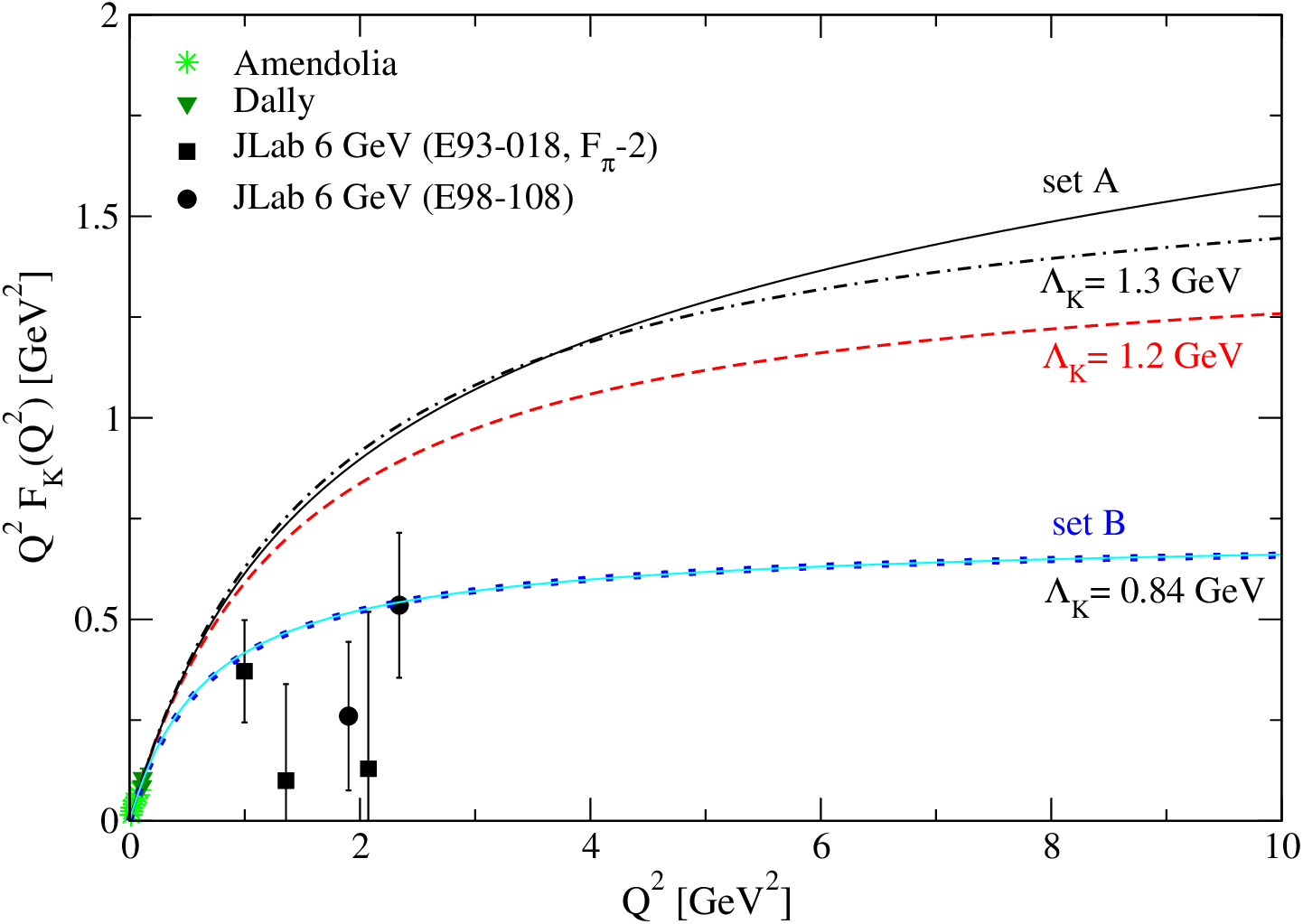}
\caption{Charged-kaon form factor multiplied by $Q^2$. The black
and cyan solid curves show sets A and B, respectively. The other
curves are monopoles with the indicated cutoffs; the cutoffs of
1.3 and 1.2 GeV are those of Models I and I$^\ast$ (Table
\ref{tab:ff}). Points show elastic scattering
\cite{Amendoliaplb1986,Dally1980} and electroproduction
extractions \cite{Carmignotto2018}. The electroproduction values
depend on the production model used in the extraction.}
\label{fig:kaon}
\end{figure}

For set A we take $(a,b,\Delta)=(0.10,0.70,-0.30)$ and
$\alpha'_q=0.50$ GeV$^{-2}$. For set B the corresponding values
are $(0.14,1.05,-0.20)$ and $0.90$ GeV$^{-2}$.
As shown in Fig.~\ref{fig:kaon}, set B is close to the monopole
with $\Lambda_K=0.84$ GeV. Set A follows the harder monopole with
$\Lambda_K=1.30$ GeV over much of the range of interest.
We use set A for the effective $\gamma^*KK$ vertex with
one kaon off its mass shell. It lies above the values inferred
from electroproduction in Ref.~\cite{Carmignotto2018}.
A comparison with continuum~\cite{Gao2017} and lattice
QCD~\cite{Ding2024} calculations of the on-shell form factor
therefore requires an assessment of the continuation to the
kaon pole. Sets A and B illustrate the sensitivity to the
assumed shape of the vertex.

\section{Results and discussion}

\subsection{Forward cross sections}\label{sec:fwd}

\begin{figure}[!tbp]
\centering
\includegraphics[width=.99\columnwidth]{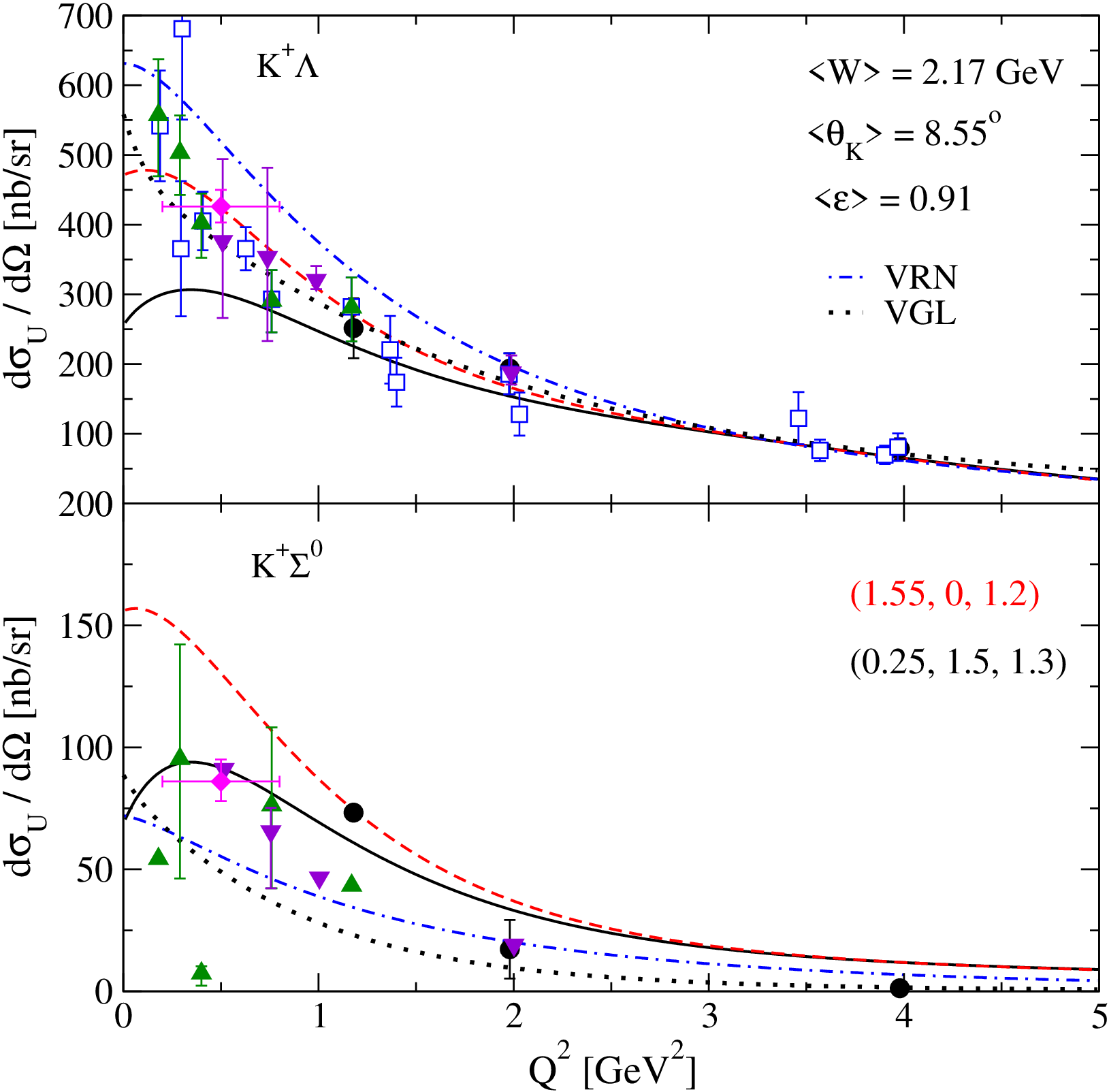}
\caption{Forward $K^+\Lambda$ and $K^+\Sigma^0$ electroproduction.
The solid black and dashed red curves show $d\sigma_U/d\Omega$
in Models~II and I$^\ast$, respectively. The triples give
$(\alpha'_1,\alpha'_2,\Lambda_K^{\rm eff})$ for Model~II and
$(\Lambda_1,0,\Lambda_K)$ for Model~I$^\ast$. The dotted black and
dash-dotted blue curves show the VGL and VRN calculations.
Earlier data are from Refs.~\cite{Mohring2003,Bebek1977}
and the compilation of Okuyama {\it et al.}~\cite{Okuyama2024}.
The magenta diamonds show the acceptance-averaged
cross sections of Ref.~\cite{Okuyama2024}. The horizontal bars on these points indicate
the $Q^2$ range and the vertical bars the statistical errors.}
\label{fig:U}
\end{figure}

\begin{figure*}[!tp]
\begin{minipage}[t]{.485\textwidth}
\centering
\includegraphics[width=.91\linewidth]{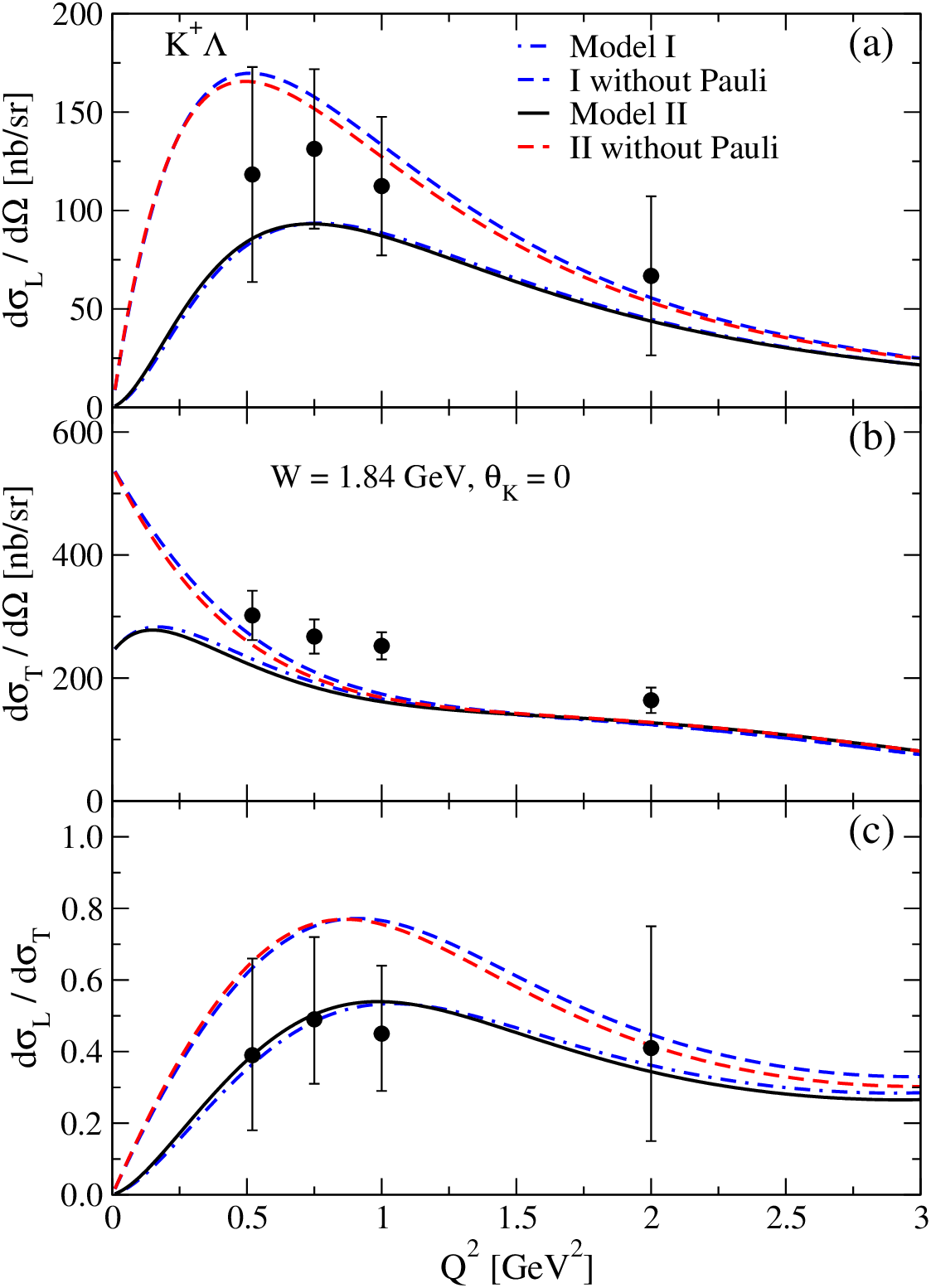}
\caption{Forward $K^+\Lambda$ electroproduction at $W=1.84$ GeV.
Panels (a) and (b) show $d\sigma_L/d\Omega$ and
$d\sigma_T/d\Omega$, respectively. Panel (c) shows their ratio.
The solid
black curve gives Model~II. The dashed red curve is the same
calculation without the Pauli term. The blue dash-dotted
curve gives Model~I, and the blue dashed curve Model~I without
the Pauli term. Points are from Ref.~\cite{Mohring2003}.
The point at $Q^2=1.00$ GeV$^2$ was measured at $W=1.81$ GeV.}
\label{fig:L}
\end{minipage}\hfill
\begin{minipage}[t]{.485\textwidth}
\centering
\includegraphics[width=.91\linewidth]{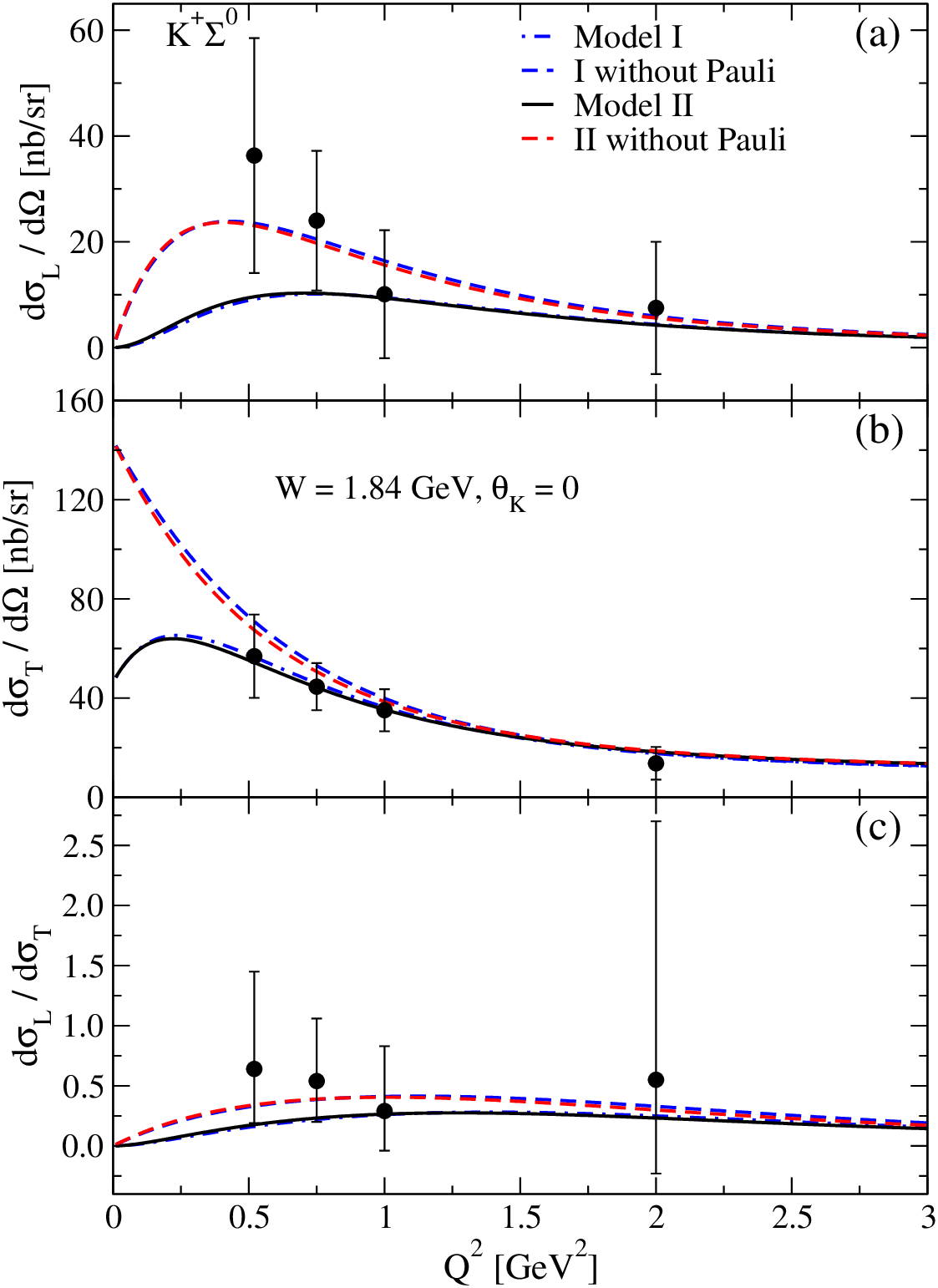}
\caption{Forward $K^+\Sigma^0$ responses. The kinematics, data
source, and curves are as in Fig.~\ref{fig:L}. The asymmetric
uncertainties in the ratios are those of the experimental separation.}
\label{fig:S}
\end{minipage}
\end{figure*}

Figure~\ref{fig:U} shows the $Q^2$ dependence of the unseparated
cross section for both hyperon channels. We evaluate the curves
at $W=2.17$ GeV, $\theta_K=8.55^\circ$, and $\epsilon=0.91$.
The measurements~\cite{Mohring2003,Bebek1977,Okuyama2024}
span different kinematics. In particular,
the azimuthal acceptance of Okuyama {\it et al.}~\cite{Okuyama2024}
extends approximately from $90^\circ$ to $270^\circ$.
Averaging Eq.~(\ref{eq:response}) over this interval for an
unpolarized beam eliminates the $TT$ term but leaves an
$LT$ contribution,
\begin{equation}
 \left\langle\frac{d\sigma_v}{d\Omega}\right\rangle_{\phi}
 =\frac{d\sigma_U}{d\Omega}
 -\frac{2}{\pi}\sqrt{\epsilon(1+\epsilon)}
 \,\frac{d\sigma_{LT}}{d\Omega}.
\end{equation}
We therefore use the diamonds of Fig. \ref{fig:U} only to indicate
the scale of the cross section. The largest separation between
Models~I$^\ast$ and II occurs at small $Q^2$. For $K^+\Sigma^0$,
Model~II passes through the measurements below $Q^2\simeq1.2$
GeV$^2$, whereas Model~I$^\ast$ lies above the data. For
$K^+\Lambda$, Model~II lies below the data for $Q^2\lesssim0.8$
GeV$^2$ and agrees with the data at larger $Q^2$. Above about 2
GeV$^2$ the unseparated cross sections provide little leverage on
the choice of proton vertex.

The curve labeled VGL in Fig.~\ref{fig:U} is our implementation
of the Vanderhaeghen--Guidal--Laget prescription
\cite{Guidal2000,VGL1998} with the $K$ and $K^*$ trajectories
and the strong couplings of GLV. Our implementation of VRN
\cite{VRN2014} uses an energy-dependent scale in the proton current, as in
the KM treatment of pion electroproduction~\cite{KM2010}.
The published VRN analysis concerned $K^+\Lambda$.
For $\Sigma^0$ the curve labeled VRN is our continuation with
$g_{Kp\Sigma^0}=4.5$ and $(g^v,g^t)_{K^*p\Sigma^0}=(-4.8,4.9)$.
These comparisons involve different hadronic amplitudes. We use
only the common exchange model of Table~\ref{tab:couplings} to
assess changes of the electromagnetic vertices.

\subsection{The Pauli current for real and virtual photons}
\label{sec:pauli}

Figures~\ref{fig:L} and \ref{fig:S} show the separated forward
cross sections and their ratio for $K^+\Lambda$ and $K^+\Sigma^0$,
respectively. To isolate the Pauli contribution we compare Model~II
with the same calculation without the Pauli term in
Eq.~(\ref{eq:proton}). We denote this calculation by II$_0$,
and the corresponding calculation with the cutoffs of Model~I
by I$_0$. The solid and red dashed curves in Figs.~\ref{fig:L}
and \ref{fig:S} thus define the fractional reduction
\begin{equation}
 R_i=1-\frac{d\sigma_i^{\rm II}/d\Omega}
                  {d\sigma_i^{{\rm II}_0}/d\Omega},
 \qquad i=L,T .
 \label{eq:delta}
\end{equation}
For each photon polarization let $\mathcal M_0$ be the
amplitude of II$_0$ and $\mathcal M_P$ the Pauli contribution.
The change in $d\sigma_i/d\Omega$ due to the Pauli current
is proportional to the spin sum of
$2\,{\rm Re}(\mathcal M_0^*\mathcal M_P)+|\mathcal M_P|^2$.
Thus $R_i>0$ when destructive interference outweighs the
positive contribution from $|\mathcal M_P|^2$.

At $W=1.84$ GeV and $Q^2=0.52$ GeV$^2$, the Pauli current
in Model~II lowers $d\sigma_L/d\Omega$ from 165 to
85.8 nb/sr for $K^+\Lambda$, a reduction of 48\%.
For $K^+\Sigma^0$ the decrease from 23.1 to 9.6 nb/sr
amounts to 58\%. The corresponding reductions in
$d\sigma_T/d\Omega$ are 13\% and 20\%, respectively.
For the longitudinal $\Lambda$ response the interference of
the Pauli current with the kaon pole contributes $-129$ nb/sr.
The Dirac--Pauli interference and the Pauli term squared
contribute $+39$ and $+13$ nb/sr, respectively. The net
interference of the Pauli current with $K^*$, $K_1$, and
$K_2^*$ exchange accounts for only about 2\% of the reduction.

For the dipole calculation we repeat this comparison with
the cutoffs of Model~I held fixed (I$_0$), since Model~I$^\ast$ uses
different cutoffs. At the same kinematics the Pauli term
reduces the longitudinal cross sections by 50\% for $K^+\Lambda$
and 61\% for $K^+\Sigma^0$. The corresponding reductions in
the transverse cross sections are about 14\% and 20\%.
The spin structure of the forward amplitudes explains why
the longitudinal response is more sensitive to the Pauli
term in both models.

\subsubsection{Transverse response}

We take the $z$ axis along the photon momentum in the
center-of-mass frame. With $E_p$, $E_Y$, and $E_K$ the energies of
the proton, hyperon, and kaon in this frame, the lower components
of the baryon spinors involve the ratios
\begin{align}
 A&=\frac{|\bm k^*|}{E_p+M}
   =\sqrt{\frac{(W-M)^2+Q^2}{(W+M)^2+Q^2}},\label{eq:ratio-A}\\
 B&=\frac{|\bm q^*|}{E_Y+M_Y}
   =\sqrt{\frac{(W-M_Y)^2-m_K^2}{(W+M_Y)^2-m_K^2}} .
 \label{eq:ab}
\end{align}
We denote the value of $A$ at the photon point by
$A_0=A(0)=(W-M)/(W+M)$.

At $\theta_K=0$ the direct kaon pole has no transverse
matrix element since $(2q-k)\cdot\epsilon_T=0$.
The proton terms in Eq.~(\ref{eq:charged})
have a common spin dependence,
\begin{equation}
 {\cal M}_p^T=iC\,\chi_Y^\dagger
 \bm\sigma\cdot\bm\epsilon_T\,\chi_p (H_D+H_P),
 \label{eq:transverse}
\end{equation}
where $C$ contains $e g_{KpY}$, the Regge factor
$(t-m_K^2){\cal R}_K$, and the spinor normalization.
The Dirac equation and $p\cdot\epsilon_T=k\cdot\epsilon_T=0$
give
\begin{equation}
 \frac{\slashed{p}+\slashed{k}+M}{s-M^2}\,
 \slashed{k}\slashed{\epsilon}_T u_p
 =\left(1+2M\frac{\slashed{p}+\slashed{k}+M}{s-M^2}\right)
 \slashed{\epsilon}_T u_p .
 \label{eq:Dirac-identity}
\end{equation}
The Dirac and Pauli amplitudes reduce to
\begin{align}
 H_D &=-\frac{F_1^p}{W+M}\left(1+B\frac{A}{A_0}\right),
 \label{eq:hd}\\
 H_P &=\frac{\kappa_p F_2^p}{2M}
       \left(A_0-B\frac{A}{A_0}\right).
 \label{eq:hp}
\end{align}

At the photon point $A_0>B$ in both channels. Hence $H_D$
and $H_P$ have opposite signs irrespective of the common
Regge phase. At $W=1.84$ GeV the Pauli current lowers
the forward $K^+\Lambda$ cross section from about 540
to 240 nb/sr. The Dirac--Pauli interference contributes
about $-380$ nb/sr and the square of the Pauli term about
$+60$ nb/sr. The net interference with $K^*$, $K_1$, and
$K_2^*$ exchange amounts to $+15$ nb/sr, about 5\% of the
reduction. For $K^+\Sigma^0$
the cross section falls from 144 to 46 nb/sr, with less than
1 nb/sr from interference with these exchanges. Thus the
suppression arises mainly from destructive interference
between the proton charge and magnetic terms. The suppression
alone does not establish double counting of the Pauli current
and meson exchange.

At the photon point both the dipole and GPD prescriptions
give $F_1^p(0)=F_2^p(0)=1$, with $\kappa_p$ factored out of
the Pauli form factor. The kaon and meson transition form
factors are also normalized to unity.
The relative strength of the charge and magnetic couplings at $Q^2=0$
is therefore independent of the electromagnetic cutoffs and
the GPD slopes. Our earlier photoproduction calculation
included only the proton charge coupling~\cite{bgyu2011}.
Here we take the real-photon limit with the couplings of
Table~\ref{tab:couplings}, including the larger value of
$g_{Kp\Sigma^0}$ used in electroproduction.

The photon points in Ref.~\cite{Mohring2003} were extrapolated
from $\theta_K\approx30^\circ$ \cite{Feller1972} to zero angle. We
compare with CLAS data at the measured angles
\cite{McCracken2010,Dey2010}. At $W=1.845$ GeV and
$\cos\theta_K=0.89$, the calculated $K^+\Lambda$ cross section
lies above the measured $284\pm20$ nb/sr without the Pauli term
and about 40\% below it with the term. For $K^+\Sigma^0$ at
$\cos\theta_K=0.90$, both calculations lie below the measured
$200\pm8$ nb/sr. Baryon resonances, which are not included in
the present model, contribute in this energy region.

\begin{figure}[!tbp]
\centering
\includegraphics[width=.92\columnwidth]{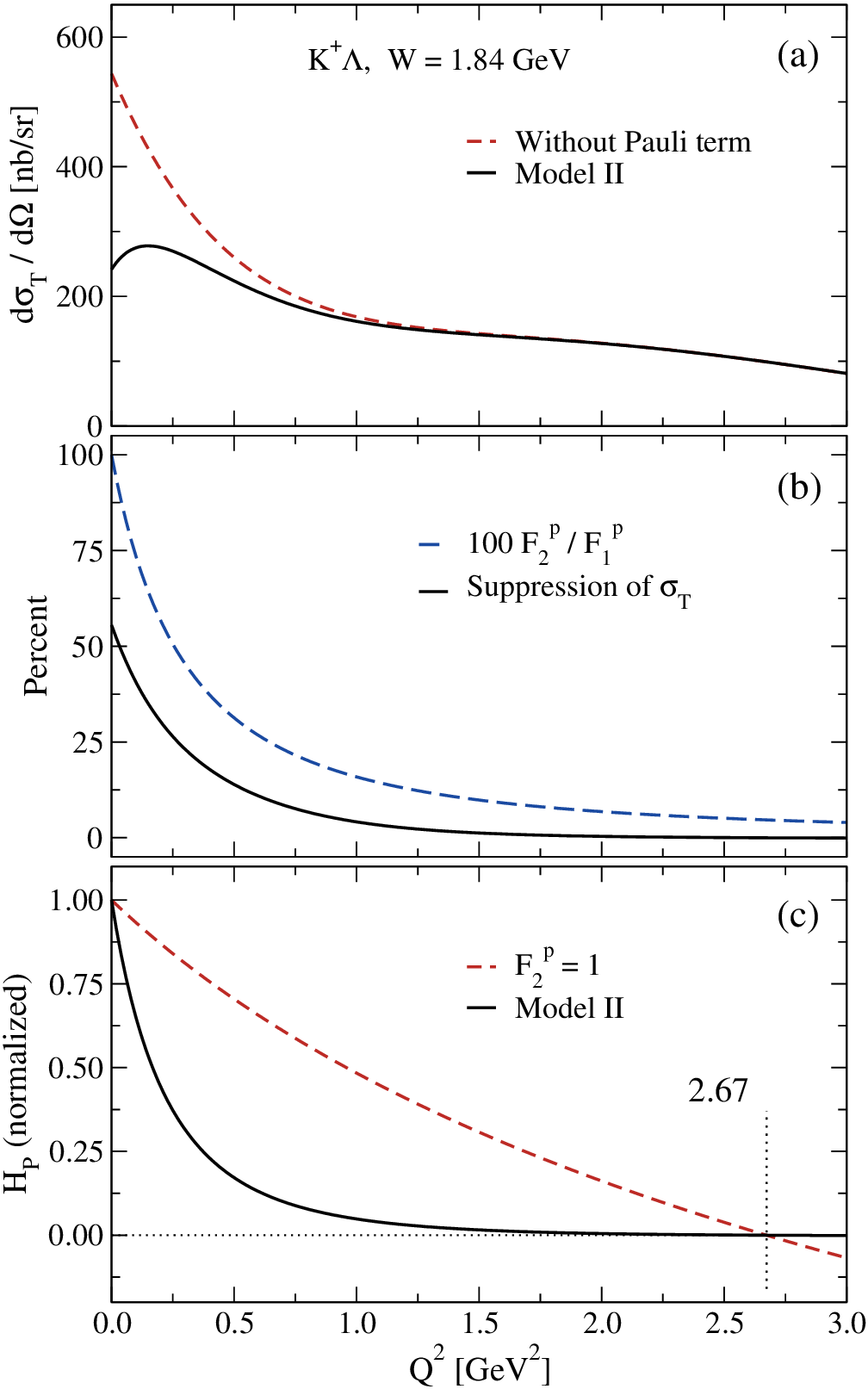}
\caption{Forward $K^+\Lambda$ production at fixed $W=1.84$ GeV.
(a) Transverse cross section in Model~II and without the Pauli
current (II$_0$). (b) Suppression $R_T$ of Eq.~(\ref{eq:delta}) and the reduced
form factor ratio $F_2^p/F_1^p$, both in percent.
(c) $H_P(Q^2)/H_P(0)$ from Eq.~(\ref{eq:hp}). The dashed
curve sets $F_2^p=1$ to isolate the kinematic factor.
The vertical line marks its zero.}
\label{fig:pauli-forward}
\end{figure}

For virtual photons the relative strength of the Dirac and Pauli
terms depends on $F_2^p/F_1^p$ as well as on the kinematic
factors in Eqs.~(\ref{eq:hd}) and (\ref{eq:hp}). In Model~I
the lower cutoff for $F_2^p$ makes it fall more rapidly than
$F_1^p$. In Model~II the different $x$ dependences and slopes
of $H_v^q$ and $E_v^q$ lead to a similar decrease of the ratio.
At $Q^2=0.52$ GeV$^2$ and $W=1.84$ GeV,
$F_2^p/F_1^p\simeq0.3$ in both models.
In Model~II, setting $F_2^p=1$ with $\kappa_p$
unchanged lowers $d\sigma_T/d\Omega$ from 220 to about
128 nb/sr. Setting only the $K^*$, $K_1$, and $K_2^*$ transition
form factors to unity changes the full Model~II result by
less than 2\%.

Figures~\ref{fig:pauli-forward}(a) and \ref{fig:pauli-forward}(b)
show that $R_T$ falls from about 56\% at the photon point
to less than 1\% at $Q^2=2$ GeV$^2$. The dashed curve in
Fig.~\ref{fig:pauli-forward}(c) isolates the kinematic
origin of part of this decrease. At fixed $W$, $B$ remains constant while
$A$ increases with $Q^2$. Even for $F_2^p=1$ the $A_0$ and $B$ terms
in Eq.~(\ref{eq:hp}) cancel when $A=A_0^2/B$.
For $K^+\Lambda$ at $W=1.84$ GeV this occurs at
$Q^2\simeq2.67$ GeV$^2$. Only the transverse Pauli amplitude
vanishes there. Both calculations still underestimate
$d\sigma_T/d\Omega$ at $Q^2=2$ GeV$^2$~\cite{Mohring2003}. We use
$W=1.84$ GeV throughout Fig.~\ref{fig:pauli-forward}.

\subsubsection{Longitudinal response}\label{sec:longitudinal}

\begin{figure}[!tbp]
\centering
\includegraphics[width=.96\columnwidth]{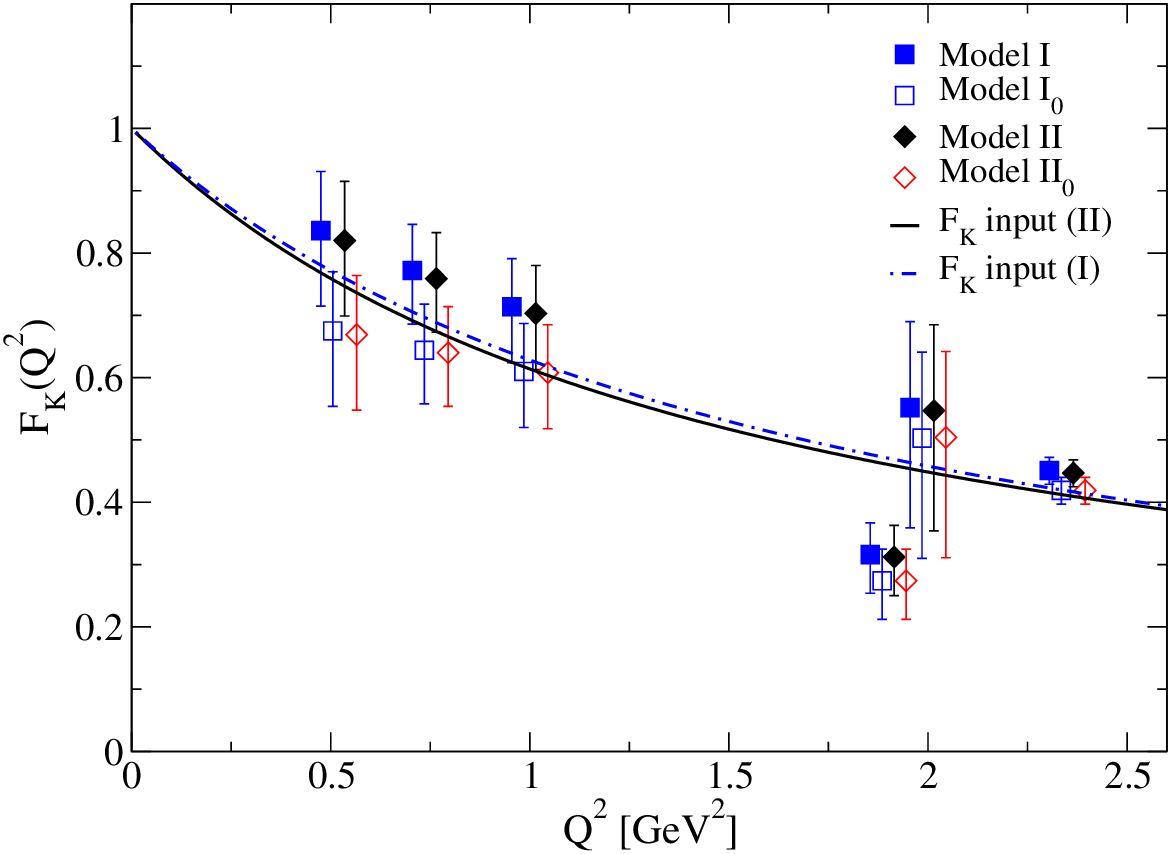}
\caption{Effective kaon form factor $F_K$, normalized to
$F_K(0)=1$, inferred from the forward $K^+\Lambda$ longitudinal
cross section. Filled symbols include the Pauli current and open
symbols omit it. Squares refer to Model~I and diamonds to
Model~II. The four points at $Q^2=0.52$, 0.75, 1.00, and
2.00 GeV$^2$ are obtained from the measurements of
Ref.~\cite{Mohring2003} at $W=1.84$, 1.84, 1.81, and 1.84 GeV,
respectively. The points at $Q^2=1.90$ and 2.35 GeV$^2$ are
obtained from the Hall A settings of Ref.~\cite{Coman2010} at
$W=2.14$ and 2.08 GeV, as used in Ref.~\cite{Carmignotto2018}.
The error bars reflect the experimental uncertainty of
$d\sigma_L/d\Omega$ and are common to the four calculations.
No uncertainty from the production model is included. The solid
and dash-dotted curves give the input $F_K(Q^2)$ of Models~II
and I. Symbols at the same $Q^2$ are displaced horizontally
for clarity.}
\label{fig:FK}
\end{figure}

For a longitudinal photon the two spin contributions to the Pauli
term add at zero angle. In the center-of-mass frame,
\begin{equation}
 C_L(\theta_K)=(2q-k)\cdot\epsilon_L=\frac{2}{Q}
 \left(|\bm k^*|E_K-k^{*0}|\bm q^*|\cos\theta_K\right).
 \label{eq:longitudinal-contraction}
\end{equation}
Using $p+k=(W,\bm 0)$ and
$i\sigma^{\mu\nu}\epsilon_{L\mu}k_\nu=
\slashed{k}\slashed{\epsilon}_L$, we obtain the kaon and
Pauli operators with the common factor $iC$ removed,
\begin{align}
 O_K &= \frac{F_K C_L}{t-m_K^2}
       (B\,\bm\sigma\cdot\hat{\bm q}-A\sigma_z),\label{eq:spin-K}\\
 O_P &=-\frac{\kappa_p F_2^p Q}{2M}
 \left(\frac{AB}{W-M}\bm\sigma\cdot\hat{\bm q}
       +\frac{\sigma_z}{W+M}\right).
 \label{eq:spin}
\end{align}
At $\theta_K=0$ both operators are proportional to $\sigma_z$.
With the common Regge factor of Eq.~(\ref{eq:charged}),
they also have the same phase up to a sign. At fixed $W$
and $Q^2$ one can therefore recover the full longitudinal
amplitude without the Pauli current by replacing $F_K$
by $F_K+\delta F_K^Y$, where
\begin{equation}
\delta F_K^Y=-\frac{\kappa_p F_2^p Q(m_K^2-t_{\rm f})}
 {2M(A-B)C_L(0)}
 \left(\frac{1}{W+M}+\frac{AB}{W-M}\right).
\label{eq:equiv}
\end{equation}
Here $t_{\rm f}$ is the forward value of $t$, and the kaon
matrix element is assumed to be nonzero. The coupling
$g_{KpY}$ cancels in the ratio of the Pauli and kaon amplitudes.
The hyperon mass enters through $B$, $t_{\rm f}$, and
$C_L(0)$. At $Q^2=0.52$ GeV$^2$ and $W=1.84$ GeV we find
$\delta F_K^Y\simeq-0.15$ for both channels. For $K^+\Lambda$
the change from 0.75 to 0.60 amounts to about 20\% of
the input value in Model~II. The same shift applied to the
value inferred from the data gives the points at the lowest
$Q^2$ in Fig.~\ref{fig:FK}. Comparing the $\Lambda$ and $\Sigma^0$ channels
at this setting therefore does little to resolve the
ambiguity. Away from collinearity the spin operators in
Eqs.~(\ref{eq:spin-K}) and (\ref{eq:spin}) are independent.

The common Regge factor also cancels in this ratio, so that
Eq.~(\ref{eq:equiv}) does not depend on the Reggeization of the
pole terms. The equal spin structure at zero angle is a
kinematic consequence of the Dirac algebra in
Eqs.~(\ref{eq:spin-K}) and (\ref{eq:spin}), and in the effective
Lagrangian (isobar) approach the kaon and proton pole terms are
relatively real. With unreggeized pole terms and the same
electromagnetic form factors, the shift in $F_K$ is therefore
identical to that of the Regge calculation. What changes is the
size of the pole terms. Without the Regge factor the pole
terms give a much larger longitudinal
cross section, the value of $F_K$ inferred from the data is
correspondingly smaller, and the same absolute shift becomes a
larger fraction of it. Isobar models usually assign different
hadronic form factors to the $s$- and $t$-channel vertices and
restore gauge invariance with a contact term. The shift then
changes with the ratio of these form factors. Since the kaon and
Pauli amplitudes remain relatively real, a change in $F_K$ can
still compensate for exclusion of the Pauli term. The ambiguity
is therefore a property of the pole terms at zero angle rather
than a consequence of the Regge description.

Splitting the proton vertex would change the result even at
zero angle. For $K^+\Lambda$ at the same kinematics, the
factor $(t-m_K^2){\cal R}_K$ has modulus 0.60 and phase
$58^\circ$. If this factor on the Pauli term alone were
replaced by its modulus, $d\sigma_L/d\Omega$ would rise from
86 to 129 nb/sr. With the factor replaced by unity, as for an
un-Reggeized Born term, it would be 119 nb/sr. All
electromagnetic form factors are held fixed in these
comparisons. Such a split introduces a relative phase between
the charge and magnetic couplings of the same vertex, which
the proton current does not have. It would also prevent exact
compensation of the complex amplitude by a real change in
$F_K$, even where the same cross section can be obtained.

Figure~\ref{fig:FK} illustrates the effect on the
interpretation of the separated data. The kaon form factor is
normalized to the kaon charge, $F_K(0)=1$, so that each point
gives the strength of the $\gamma^*KK$ vertex at the measured
$Q^2$ relative to that of a pointlike kaon. At each setting we
vary only $F_K$ to reproduce the measured longitudinal cross
section. Since the cross section depends quadratically on $F_K$,
two values reproduce each measurement. We retain the one connected
continuously to the model input. Repeating the procedure at the
upper and lower limits of the measured cross section gives the
error bars in Fig.~\ref{fig:FK}. Because the cross section rises faster
than linearly with $F_K$, these error bars are asymmetric about the
central value. Equation (\ref{eq:equiv}) shifts the upper and
lower limits by the same amount as the central value, so that the
same error bars apply with and without the Pauli term. At the first
setting the measurement gives 0.82 with the Pauli term and 0.67
without it. The absolute shift is independent of the value of
$F_K$ from which one starts.

The other ingredients of the production model have a much
smaller effect on these values. At zero angle the
natural-parity $K^*$ and $K_2^*$ exchanges do not contribute
to the longitudinal amplitude. The choice of the $K^*$ phase,
the omission of $K_2^*$ exchange, or a cutoff
$\Lambda_{K_2^*}=1.80$ GeV therefore leaves the inferred $F_K$
unchanged. Replacing the GPD moments by the dipole form factors
of Model~I changes it from 0.82 to 0.84 at $Q^2=0.52$ GeV$^2$
and leaves it at 0.55 at $Q^2=2.00$ GeV$^2$. In the present
model the proton Pauli current is thus the main source of
model dependence in $F_K$ extracted from parallel kinematics.

At the two Hall A settings the shifts are only 0.04 and
0.03, respectively. The values with and without the Pauli
current both lie above the
central values of about 0.14 and 0.23 obtained with VGL, as read
from Fig.~3 of Ref.~\cite{Carmignotto2018}. That analysis
also ties the $K^*$ transition cutoff to the kaon cutoff.
The difference between the VGL analysis and ours thus extends beyond
the treatment of the Pauli current. The values in
Fig.~\ref{fig:FK} refer to the effective production
vertex. The experimental $L/T$ separation itself is unchanged.

In Figs.~\ref{fig:L} and \ref{fig:S}, the dipole prescription in
Model~I gives results close to those of Model~II in
both channels.

\subsection{Comparison at the measured Hall C and Hall A kinematics}

\begin{figure}[!tbp]
\centering
\includegraphics[width=.90\columnwidth]{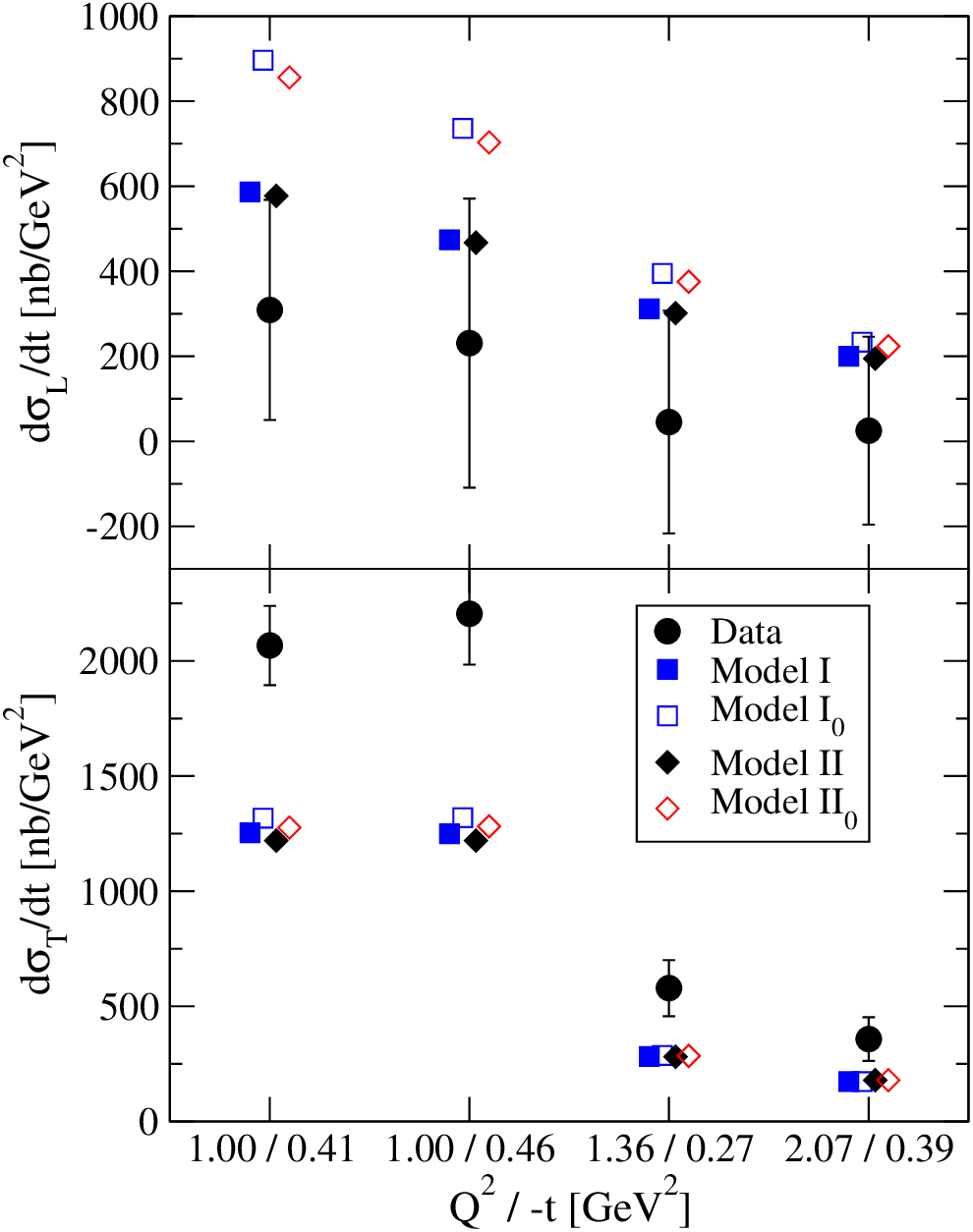}
\caption{Separated $K^+\Lambda$ cross sections
$d\sigma_L/dt$ (top) and $d\sigma_T/dt$ (bottom) in the original
Hall C bins. The tick labels give $Q^2$ and $-t$. From left to
right the bins are at $W=1.81$, 1.81, 2.31, and 2.31 GeV. The
first two are from E93-018 and the last two from F$_\pi$-2. The
kinematics, central values, and quoted uncertainties are from
Table 5.4 of Ref.~\cite{CarmignottoThesis}. The same experiments
are discussed in Ref.~\cite{Carmignotto2018}. The calculations use
the listed bin centers without rescaling. Filled symbols include
the proton Pauli current and open symbols omit it. Squares refer
to Model~I and diamonds to Model~II. Symbols in the same bin are
displaced horizontally for clarity.}
\label{fig:hallc}
\end{figure}

For the Hall C measurements of Carmignotto, Horn, and
collaborators \cite{Carmignotto2018,CarmignottoThesis} we use the
original $t$ bins before rescaling to common kinematics
(Fig.~\ref{fig:hallc}). Including the Pauli current brings
$d\sigma_L/dt$ closer to the measured central value in all four
bins. The largest deviation falls from about twice the quoted
uncertainty to about one. The experimental uncertainties,
particularly in F$_\pi$-2, leave the shape of $F_2^p$ poorly
constrained. The calculated $d\sigma_T/dt$ is already too small
without the Pauli term. With it, the two E93-018 predictions fall
below the data by four to five quoted uncertainties. This
discrepancy limits the precision with which the proton vertex can
be constrained. The missing transverse strength may come from
$s$-channel resonances, Regge cuts, or other mechanisms not
included here. A missing natural-parity contribution would leave
the forward longitudinal response unchanged. A contribution with a
longitudinal component, however, would interfere with the kaon and
Pauli amplitudes and alter the inferred $F_K$.

\begin{figure}[!tbp]
\centering
\includegraphics[width=.99\columnwidth]{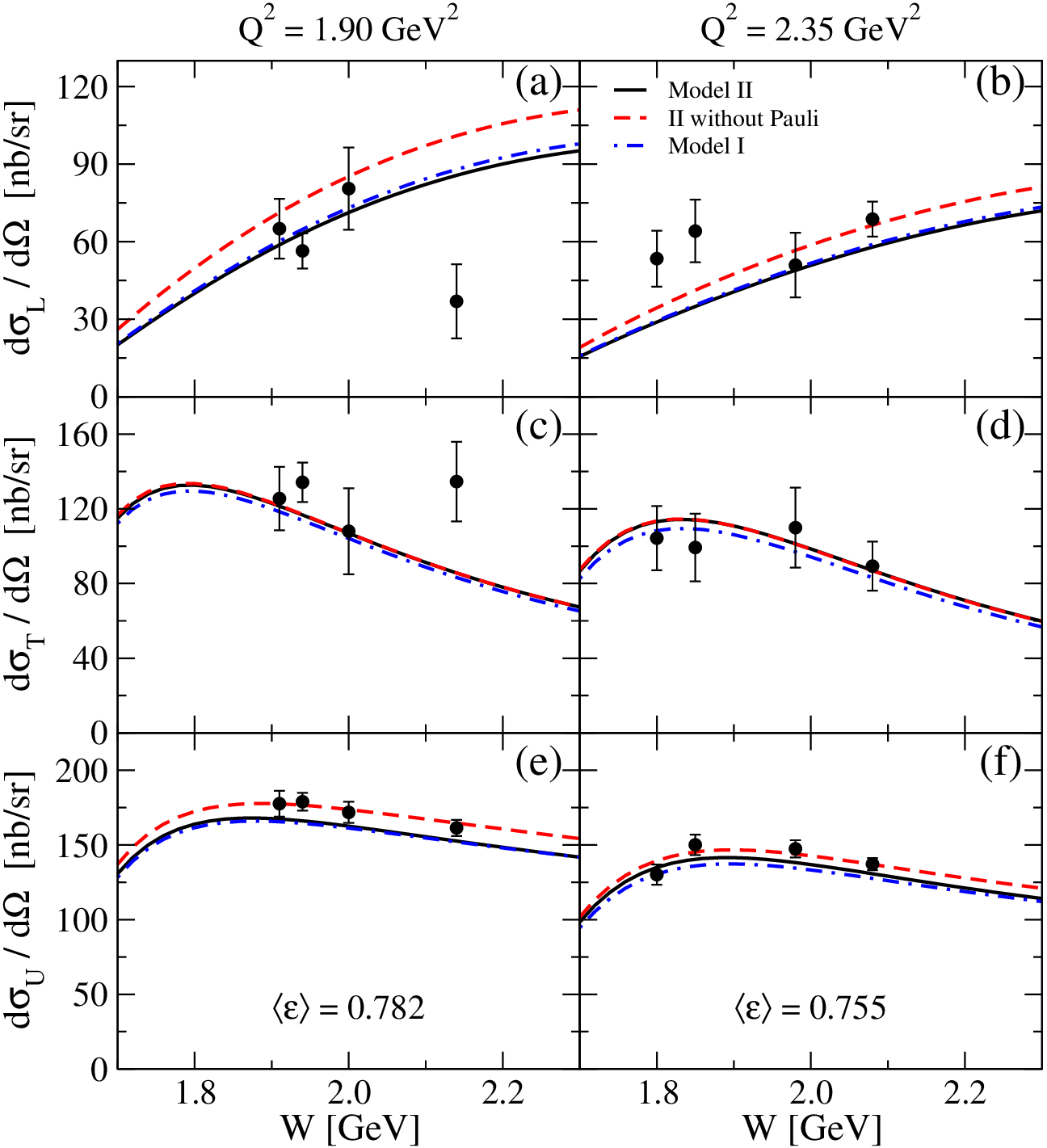}
\caption{Parallel $K^+\Lambda$ electroproduction at $Q^2=1.90$
(left) and 2.35 GeV$^2$ (right). The top, middle, and bottom
rows show $d\sigma_L/d\Omega$, $d\sigma_T/d\Omega$,
and $d\sigma_U/d\Omega$, respectively. The Hall A data
are from E98-108~\cite{Coman2010}. Error bars in (a)--(d)
include statistical and systematic uncertainties. Panels (e)
and (f) show the measurements at the highest $\epsilon$ for
each $W$, with statistical errors only. The corresponding
curves use $\langle\epsilon\rangle=0.782$ and 0.755,
respectively; with the $\epsilon$ of each measurement
(0.70--0.81) they change by at most 3\%. The line styles are as in Fig.~\ref{fig:L}.}
\label{fig:energy}
\end{figure}

The Hall A data of Coman {\it et al.} \cite{Coman2010} test
the energy dependence at fixed $Q^2$. In parallel kinematics
we evaluate $t$ at its forward value for each $W$. As shown
in Fig.~\ref{fig:energy}, Models~I and II give similar
results. Both overestimate $d\sigma_L/d\Omega$ at the highest energy
for $Q^2=1.90$ GeV$^2$ and underestimate it at the two lowest
energies for $Q^2=2.35$ GeV$^2$. In a
separate calculation (not shown), setting $F_2^p=1$ enhances
$|\mathcal M_P|^2$ and leads to an overestimate at all eight
settings. The calculated $d\sigma_T/d\Omega$ passes through
the transverse data within the quoted errors except at the
highest energy for $Q^2=1.90$ GeV$^2$. In the bottom row of
Fig.~\ref{fig:energy}, Models~I and II reproduce the
unseparated cross section at all eight settings to within
about 8\%.

The longitudinal results depend on the kinematics. Without
the Pauli term the curves lie closer to the four forward
Hall C points in each channel (Figs.~\ref{fig:L} and
\ref{fig:S}). Including it improves the description of the
Hall A longitudinal data (Fig.~\ref{fig:energy}) and of the
Hall C $t$ bins (Fig.~\ref{fig:hallc}). Models~I and II
describe the Hall A data equally well.

\subsection{Sensitivity to the form-factor shapes}

At the four forward settings of Ref.~\cite{Mohring2003}, with
$Q^2=0.52$, 0.75, 1.00, and 2.00 GeV$^2$, we replace the vertices
of Model~II by those of Model~I without readjusting any parameter.
At zero angle the kaon pole has no transverse matrix element. The
change in $d\sigma_T/d\Omega$ therefore comes entirely from the
proton form factors, and it stays below one third of the quoted
experimental uncertainty in both channels. In $d\sigma_L/d\Omega$
the changes at the proton and kaon vertices largely compensate,
and the net change is less than 4\% of an uncertainty. Omitting
the Pauli current, by contrast, shifts $d\sigma_L/d\Omega$ for
$K^+\Lambda$ by up to one and a half uncertainties. The GPD and
dipole descriptions of the proton thus lead to similar forward
responses, and the Pauli current matters much more than the
choice of proton form factors.

\subsection{Longitudinal and transverse strength at fixed $x_B$ and $t$}

\begin{figure}[!tbp]
\centering
\includegraphics[width=.94\columnwidth]{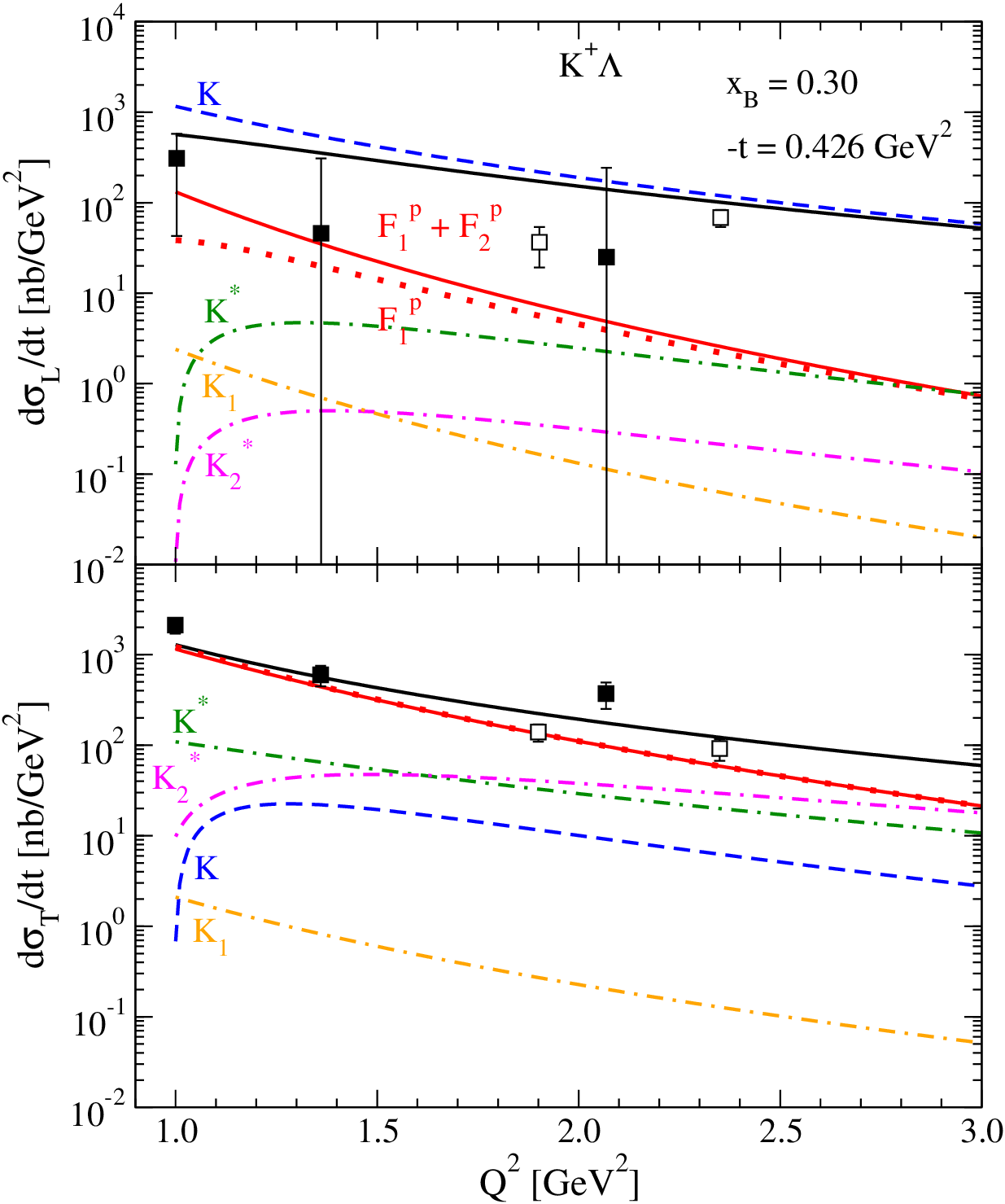}
\caption{Model~II at $x_B=0.30$ and $-t=0.426$ GeV$^2$ for
$K^+\Lambda$. Black curves are coherent sums. Red solid and dotted
curves show the proton term with and without the Pauli coupling.
Blue, green, magenta, and orange curves denote $K$, $K^*$,
$K_2^*$, and $K_1$ exchange, respectively. Filled and open symbols
are the E93-018/F$_\pi$-2 and E98-108 results, respectively,
rescaled to $-t=0.40$ GeV$^2$ in Ref.~\cite{Carmignotto2018}.}
\label{fig:fixed}
\end{figure}

\begin{figure*}[!tp]
\begin{minipage}[t]{.485\textwidth}
\centering
\includegraphics[width=.94\linewidth]{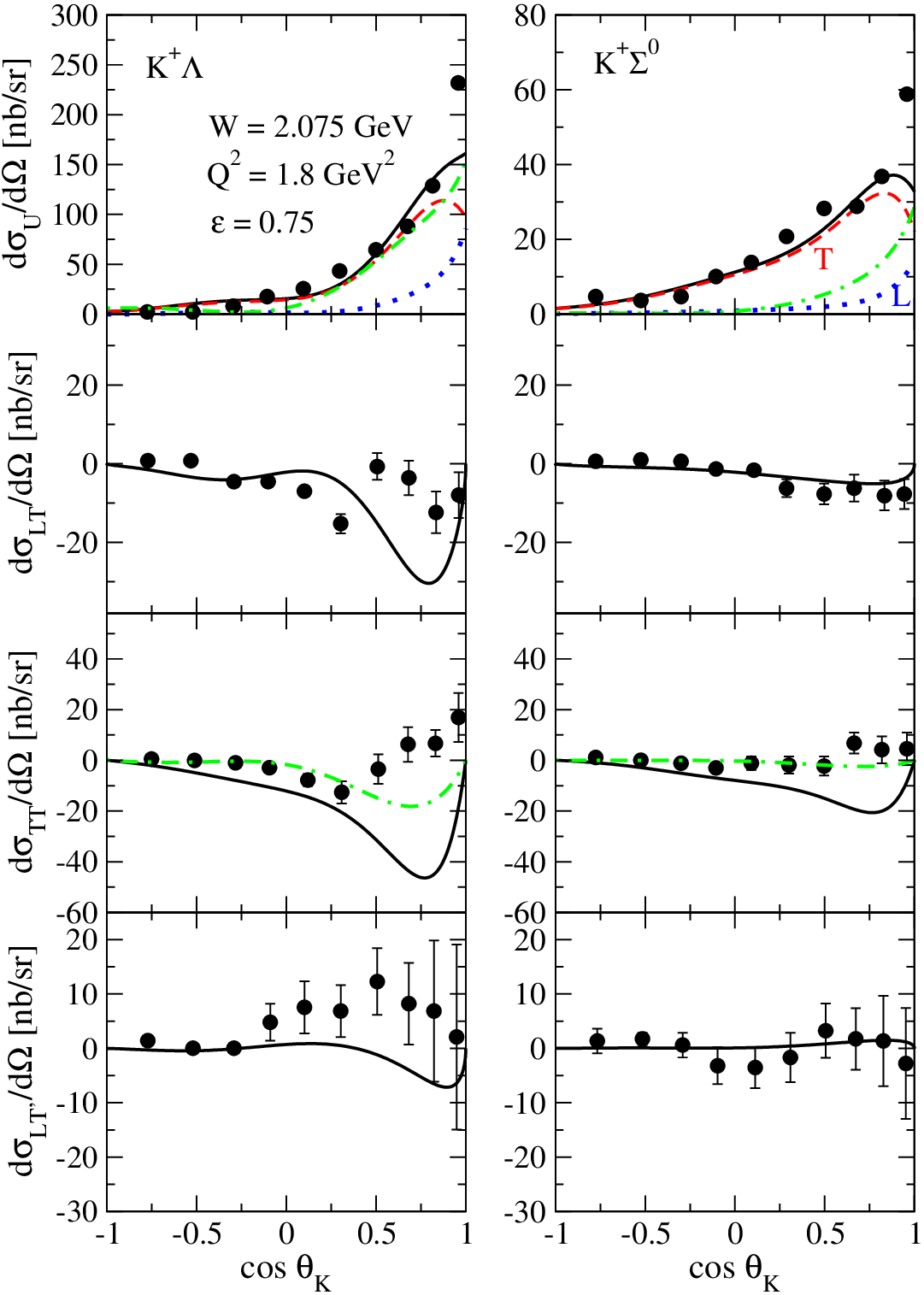}
\caption{Angular distributions for $K^+\Lambda$ (left) and
$K^+\Sigma^0$ (right) at $W=2.075$ GeV and $Q^2=1.80$ GeV$^2$.
From top to bottom the panels show $d\sigma_U/d\Omega$,
$d\sigma_{LT}/d\Omega$, $d\sigma_{TT}/d\Omega$, and
$d\sigma_{LT'}/d\Omega$. Black curves show Model~II with
$\epsilon=0.75$. The red dashed and blue dotted curves in the top
row give $d\sigma_T/d\Omega$ and $d\sigma_L/d\Omega$,
respectively. The green dash-dotted curves in the first and third
rows omit only $K_2^*$ exchange. The CLAS data~\cite{Carman2013}
and the calculations follow the convention of
Eq.~(\ref{eq:response}).} \label{fig:angles}
\end{minipage}\hfill
\begin{minipage}[t]{.485\textwidth}
\centering
\includegraphics[width=.94\linewidth]{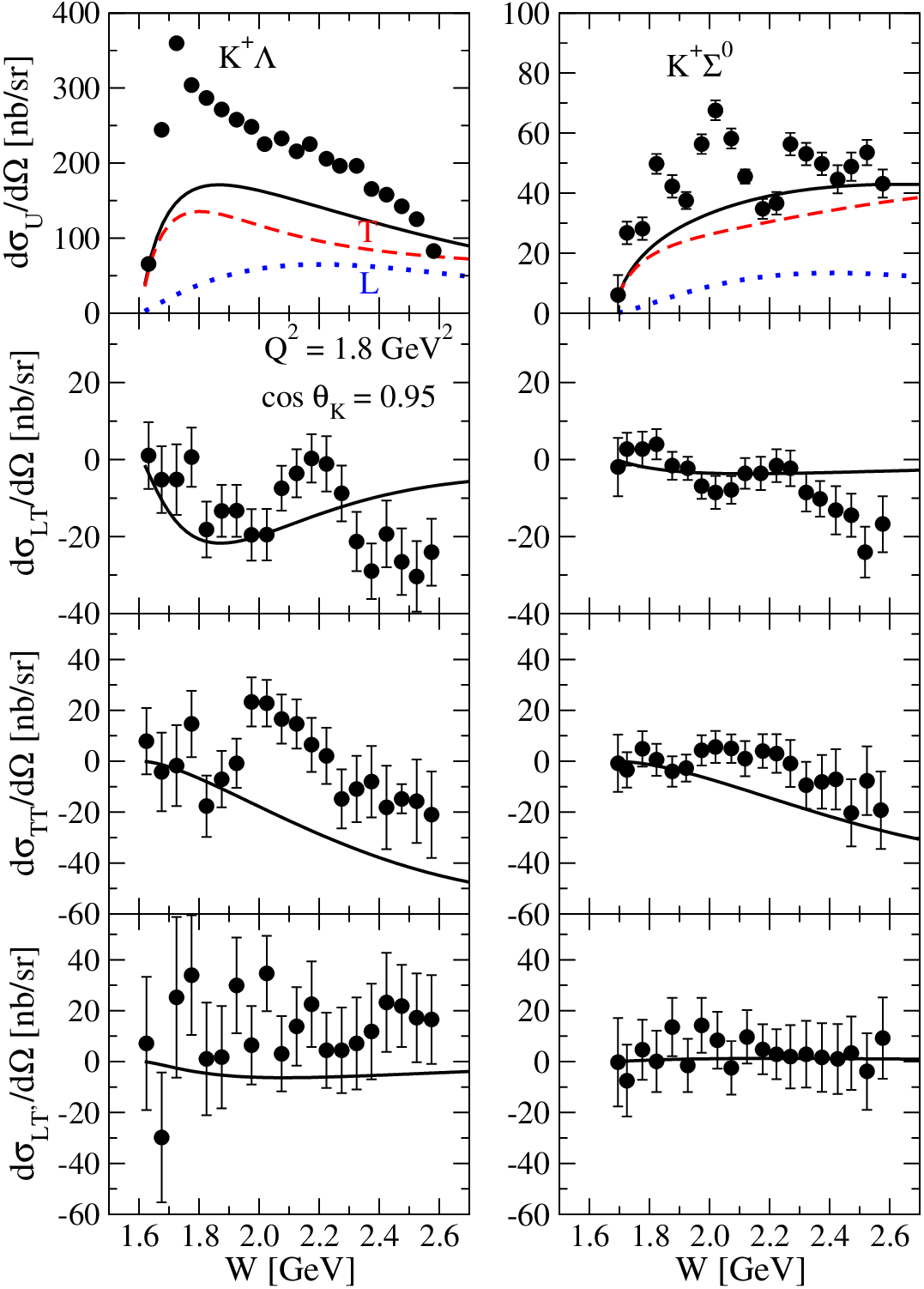}
\caption{Energy dependence of the responses in
Fig.~\ref{fig:angles} at $\cos\theta_K=0.95$ and $Q^2=1.80$
GeV$^2$. The black curves give Model~II, with $\epsilon$ in
Eq.~(\ref{eq:unseparated}) evaluated at each $W$ for the beam
energy of 5.499 GeV. The value of $\epsilon$ decreases from 0.86
at $W=1.7$ GeV to 0.52 at $W=2.5$ GeV. The red dashed and blue
dotted curves in the top row give $d\sigma_T/d\Omega$ and
$d\sigma_L/d\Omega$, respectively. Data are from
CLAS~\cite{Carman2013}.} \label{fig:W}
\end{minipage}
\end{figure*}

At fixed $x_B=Q^2/(2p\cdot k)$ the energy varies according to
\begin{equation}
 W^2=M^2+Q^2(1/x_B-1).
\end{equation}
Figure~\ref{fig:fixed} follows this trajectory at a common $t$.
The symbols were rescaled in Ref.~\cite{Carmignotto2018} to
$x_B=0.30$ and $-t=0.40$ GeV$^2$ using a reaction model.
At $Q^2=1$ GeV$^2$ this choice lies just outside the physical
region, since $-t_{\rm f}=0.425$ GeV$^2$. We use $-t=0.426$
GeV$^2$ for the curves and show the rescaled points only to
illustrate the trend. Quantitative comparisons use the original
settings in Figs.~\ref{fig:hallc} and \ref{fig:energy}.
The kaon pole gives the largest
individual longitudinal contribution. The separate proton and
kaon curves refer to a projection on physical photon polarizations
in the chosen frame. The sum of the Dirac and kaon terms is conserved, as is the
Pauli term. Interference precludes adding the
individual cross sections.

Near the upper end of the plotted range the tensor exchange
becomes comparable to the proton contribution to $d\sigma_T/dt$.
At $Q^2=3$ GeV$^2$, raising $\Lambda_{K_2^*}$ from 1.35 to
1.80 GeV increases $d\sigma_T/dt$ by about a third and changes
$d\sigma_L/dt$ by less than 1\%. An uncertainty in the tensor
transition form factor can thus obscure the dependence of
$d\sigma_T/dt$ on the proton vertex.

Extending this calculation to $Q^2=5.5$ GeV$^2$, we find that
Models~I and II differ by only about 5\% in $d\sigma_L/dt$ and
3\% in $d\sigma_T/dt$.
At this point the difference in $d\sigma_L/dt$ can be traced
almost entirely to $F_K$ and that in $d\sigma_T/dt$ to the
proton form factors.

\subsection{Tensor-meson exchange and interference responses}\label{sec:interf}

The azimuthal dependence offers a further test of the relative
phases of the amplitudes. Figures~\ref{fig:angles} and \ref{fig:W}
compare Model~II with the CLAS measurements at a beam energy of
5.499 GeV \cite{Carman2013}. The full angular range is displayed
to show where the forward approximation deteriorates.

The green dash-dotted curves in Fig.~\ref{fig:angles} show what is
lost when $K_2^*$ exchange is omitted with the $SU(3)_F$ values of
the $K^*pY$ couplings held fixed. Summed over the four points in
each channel with $0.28<\cos\theta_K<0.83$, the calculated
$d\sigma_U/d\Omega$ accounts for about four fifths of the
measured strength for $\Lambda$ and about a quarter for $\Sigma^0$.
Including $K_2^*$ exchange brings these fractions to 100\% and
93\%, respectively, and the curves pass through the data at
these angles. The differences include interference with the
other exchanges. A harder transition form factor
($\Lambda_{K_2^*}=1.80$ GeV) overshoots both sums. Model~I
gives nearly the same fractions. Since the choice of
$\Lambda_{K_2^*}$ was guided by these data, the interference
responses provide an independent test of the tensor amplitude.
Close to zero angle the data rise more steeply than the
calculation, particularly for $\Sigma^0$.

The improvement in $d\sigma_U/d\Omega$ comes at the expense of
$d\sigma_{TT}/d\Omega$. For $K^+\Lambda$ at $\cos\theta_K\simeq0.83$
the measured $d\sigma_{TT}/d\Omega$ is slightly positive. Including
$K_2^*$ exchange drives the prediction from about $-15$ to
$-45$ nb/sr. This response probes the interference of
amplitudes for opposite transverse photon helicities. A
common monopole factor changes the strength of the tensor
exchange but leaves the relative magnitudes and phases of
its helicity amplitudes unchanged.

The responses $d\sigma_{LT}/d\Omega$ and $d\sigma_{LT'}/d\Omega$
probe the real and imaginary parts of the interference between
longitudinal and transverse amplitudes, respectively. The common
phase of the charged-kaon and proton terms cancels in their mutual
interference. Relative phases with the other trajectories can give
a finite $d\sigma_{LT'}/d\Omega$. The calculated response remains
small. In the $\Lambda$ channel it becomes negative at forward
angles and misses the positive strength of the data. The forward
energy scan in Fig.~\ref{fig:W} also shows missing strength in
$d\sigma_U/d\Omega$ at low $W$. Regge-plus-resonance
calculations~\cite{Corthals2007} illustrate how baryon excitations
can modify the two channels in this region. Resonance amplitudes
and Regge cuts could also alter the relative phases. The
discrepancies alone do not identify the missing contributions.

\subsection{Recoil polarization}\label{sec:recoil}

The polarization of the recoiling $\Lambda$ normal to the
reaction plane, along $\bm k^*\times\bm q^*$, measures the
interference between amplitudes for opposite recoil spin
projections. Integrating the cross sections for the two
projections over the full azimuth gives
\begin{equation}
P_\Lambda=\frac{d\sigma_T^{+}-d\sigma_T^{-}
+\epsilon\,(d\sigma_L^{+}-d\sigma_L^{-})}
{d\sigma_T^{+}+d\sigma_T^{-}+\epsilon\,(d\sigma_L^{+}+d\sigma_L^{-})}.
\label{eq:recoil}
\end{equation}
Only the transverse terms survive for a real photon.

\begin{figure}[!tbp]
\centering
\includegraphics[width=.93\columnwidth]{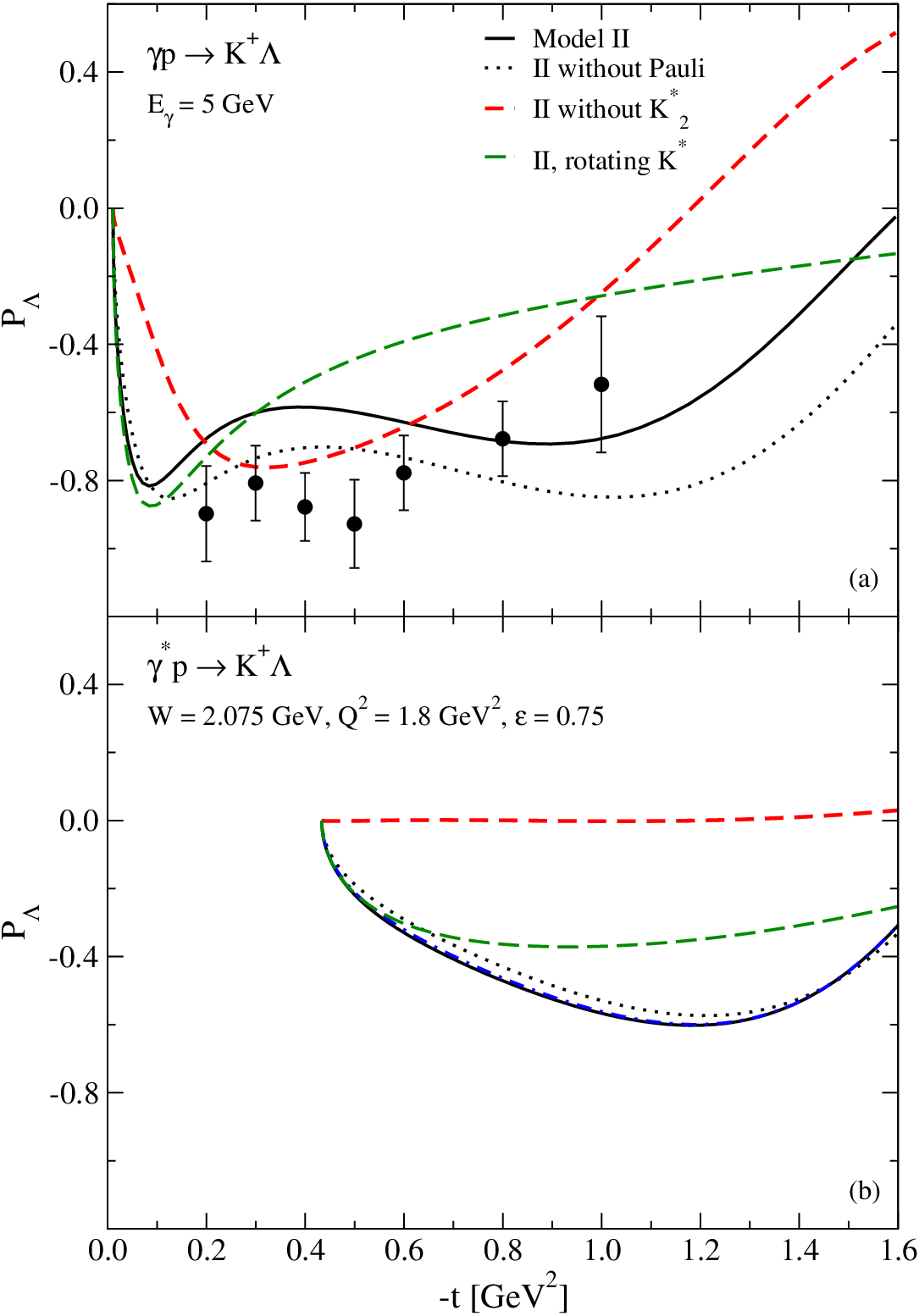}
\caption{Induced $\Lambda$ polarization for $K^+\Lambda$ as a
function of $-t$. (a) Real-photon limit at $E_\gamma=5$ GeV, with
the data of Ref.~\cite{Vogel1972}. The solid curve includes the
proton Pauli current and $K_1$ exchange with the constant $K^*$
and $K_1$ phases of Sec. II C, and therefore differs from the
photoproduction result of Ref.~\cite{bgyu2011}. The choice of the
$K_1$ phase has a negligible effect at the real-photon
point. The difference from Ref.~\cite{bgyu2011} arises from the
$K^*$ phase at large $-t$ and from the Pauli current, which
reduces the magnitude of $P_\Lambda$. (b) Electroproduction at
$W=2.075$ GeV, $Q^2=1.8$ GeV$^2$, and $\epsilon=0.75$, the
kinematics of Fig.~\ref{fig:angles}. The solid black, dotted black,
and dash-dotted blue curves give Model~II, Model~II without the
Pauli current, and Model~I, respectively. The dashed red
curves omit $K_2^*$ exchange and the long-dashed green curves use the rotating
$K^*$ phase, both in Model~II.} \label{fig:recoil}
\end{figure}

Figure~\ref{fig:recoil}(a) shows the real-photon limit at
$E_\gamma=5$ GeV. Without the Pauli current the calculation
reduces to the proton charge coupling and the exchanges of
Ref.~\cite{bgyu2011}, except for the $K^*$ and $K_1$ phases. With
the rotating $K^*$ phase of that work it reproduces the
photoproduction result (not shown). The $K_1$ phase has almost no
effect at the photon point, while the constant $K^*$ phase
describes the $-t$ dependence of the measured polarization better
than the rotating one and also slightly improves the agreement
with the measured differential cross section. At the photon point
the Pauli current improves neither the differential cross section
nor the recoil polarization.

Figure~\ref{fig:recoil}(b) shows the same observable at $Q^2=1.8$
GeV$^2$. Models~I and II give nearly the same polarization over
the full $-t$ range, and omitting the Pauli current changes it
little, since $F_2^p$ falls rapidly at this $Q^2$. Excluding
$K_2^*$ exchange, in contrast, removes the polarization almost
entirely. The induced polarization at this $Q^2$ is therefore
determined by the tensor amplitude and is insensitive to the
proton form factors. The rotating $K^*$ phase reduces the
magnitude of the polarization at large $-t$. The CLAS
measurement~\cite{Gabrielyan2014}, integrated over $Q^2$ with
$\langle Q^2\rangle=1.90$ GeV$^2$, finds negative polarization of
similar size at forward angles. Together with the forward
transverse cross sections, which the rotating phase underestimates
by more than a factor of 2 at $Q^2=2$ GeV$^2$
(Sec.~\ref{sec:regge}), these data favor the constant $K^*$ phase.
A measurement of $P_\Lambda$ at fixed $Q^2$ would test whether a
single tensor amplitude describes both the photon-helicity and
recoil-spin interferences.

\section{Conclusions}

The treatment of the proton Pauli current affects the
interpretation of forward kaon electroproduction. In both
the dipole and GPD parametrizations the Pauli term reduces
the longitudinal cross section by about one half at
$W=1.84$ GeV and $Q^2=0.52$ GeV$^2$. At zero angle the
longitudinal kaon and Pauli amplitudes have the same spin
structure. With a common Regge phase the exclusion of the
Pauli current can be compensated exactly at fixed $W$ and
$Q^2$ by a change in the effective kaon form factor.
For $K^+\Lambda$ the shift at this setting is about 20\%
of the input value in Model~II. Its magnitude depends on
the proton form factors.

The corresponding shifts for $\Lambda$ and $\Sigma^0$ are
nearly equal at these kinematics. A more direct way of
distinguishing the kaon and Pauli contributions is to measure the
$t$ dependence of the separated cross sections at fixed
$Q^2$. Away from zero angle their spin structures differ,
and the transverse cross section provides an additional
constraint on the proton current.

In photoproduction the suppression at forward angles arises
mainly from destructive interference between the proton
charge and magnetic terms; their interference with the meson
exchanges changes the cross section by a few percent. In
electroproduction the decrease of $F_2^p/F_1^p$ and a
kinematic cancellation in the transverse Pauli amplitude
weaken this interference, so that the complete proton vertex
can be included. The charge and magnetic couplings enter the same
proton pole term, so that their relative strength and phase do
not depend on the Reggeization of that term or on a hadronic
form factor common to the proton vertex. The strong Dirac--Pauli
interference in photoproduction, the rapid decrease of the
transverse Pauli contribution with increasing $Q^2$, and its
sizable longitudinal contribution should therefore persist in
isobar descriptions that include the complete proton vertex.
The size of the interference with the meson exchanges, by
contrast, depends on the hadronic model. A combined analysis of photo- and
electroproduction with the complete proton vertex remains to
be carried out. The GPD moments allow us to
separate the effects of the large-$x$ weights from those
of the slopes. The slopes used here describe effective
production vertices. Within this effective description the
GPD moments provide a common framework in which partonic
contributions to the production amplitude can be examined
at higher $Q^2$. The dipole and GPD parametrizations give similar
separated responses, and both underestimate the transverse
strength near $W=1.81$ GeV.

With the $K^*pY$ couplings fixed by $SU(3)_F$ symmetry,
$K_2^*(1430)$ exchange accounts for much of the unseparated
strength at intermediate angles. The predicted
$d\sigma_{TT}/d\Omega$ is too negative in both channels.
This discrepancy constrains the helicity structure of the
$\gamma^*KK_2^*$ transition and its interference with
the other amplitudes.
The same tensor exchange produces a sizable negative
polarization of the recoiling $\Lambda$, which is almost
insensitive to the proton current. A measurement of this
polarization together with the interference responses at fixed
$Q^2$ would constrain the relative phases of the exchanged mesons.

\begin{acknowledgments}
This work was supported by the National Research Foundation of
Korea (NRF) under Grant No.~NRF-2022R1A2B5B01002307 and by the
Institute for Basic Science (IBS-R031-D1).
\end{acknowledgments}
\section*{Data availability}
The data supporting the findings of this article are included
in the article and in the published sources cited in the
figure and table captions.

\appendix*
\section{Normalization of the kaon moments}
The valence-number sum rule for each flavor in Eq.~(\ref{eq:Hkaon})
requires
\begin{equation}
 1=N_f\int_0^1dx\,x^{-a}(1-x)^{b_f}
   =N_f B(1-a,1+b_f),
\end{equation}
where $B$ is the Euler beta function. It follows that
\begin{equation}
 N_f=\frac{\Gamma(2-a+b_f)}
 {\Gamma(1-a)\Gamma(1+b_f)} .
\end{equation}
Thus $F_K(0)=2/3+1/3=1$. The values
$(N_u,N_{\bar s})=(1.71,1.23)$ for A and $(1.775,1.492)$ for B
satisfy this condition.
At the photon point we consider only the transverse response.
In taking a longitudinal limit one must preserve the charge
normalization, since the longitudinal polarization vector
contains a factor $1/Q$.

\end{document}